\documentclass[11pt,letterpaper]{article}
\usepackage[margin=0.98in]{geometry}
\usepackage[T1]{fontenc}
\usepackage{lmodern}
\usepackage{amsmath,amssymb,amsthm,mathtools,bm}
\usepackage{graphicx,booktabs}
\usepackage{algorithm,algorithmic}
\usepackage{placeins}
\usepackage[font=small,labelfont=bf]{caption}
\usepackage{microtype}
\usepackage{cite}
\usepackage[hidelinks,bookmarksnumbered]{hyperref}
\hypersetup{
  pdftitle={Random Batch Ewald with Prolates for Molecular Dynamics Simulations of Charged Systems},
  pdfauthor={Jiuyang Liang, Junyu Lin, Zhenli Xu},
  pdfkeywords={molecular dynamics simulations, Coulomb interactions, prolate spheroidal wave function, random batch importance sampling, variance reduction}
}
\numberwithin{equation}{section}
\numberwithin{algorithm}{section}
\newtheorem{theorem}{Theorem}[section]
\newtheorem{lemma}[theorem]{Lemma}
\newcommand{\R}{\mathbb{R}}
\newcommand{\E}{\mathbb{E}}
\newcommand{\Kset}{\mathcal{K}}
\newcommand{\Nker}{\mathcal{N}}
\newcommand{\Fker}{\mathcal{F}}

\allowdisplaybreaks[1]
\title{\LARGE\bfseries Random Batch Ewald with Prolates for\\Molecular Dynamics Simulations of Charged Systems\thanks{\textbf{Funding.} This work is supported by the National Key R\&D Program of China (Grant No. 2024YFA1012403) and the National Natural Science Foundation of China (Grant Nos. 12325113, 12401570, and 12426304). J. Liang is partially supported by the China Postdoctoral Science Foundation (Grant No. 2024M751948). The authors would like to thank the support from the SJTU Kunpeng \& Ascend Center of Excellence.}}
\author{Jiuyang Liang\thanks{School of Mathematical Sciences, Shanghai Jiao Tong University, Shanghai 200240, China, and Center for Computational Mathematics, Flatiron Institute, Simons Foundation, New York, New York 10010, USA
  (\mbox{\href{mailto:liangjiuyang@sjtu.edu.cn}{\nolinkurl{liangjiuyang@sjtu.edu.cn}}}).}
\and Junyu Lin\thanks{School of Mathematical Sciences, Shanghai Jiao Tong University, Shanghai 200240, China
  (\mbox{\href{mailto:linjunyu@sjtu.edu.cn}{\nolinkurl{linjunyu@sjtu.edu.cn}}}).}
\and Zhenli Xu\thanks{School of Mathematical Sciences, Shanghai Jiao Tong University, Shanghai 200240, China, and SOG AI-Technology Co. Ltd., Shanghai, China
  (\mbox{\href{mailto:xuzl@sjtu.edu.cn}{\nolinkurl{xuzl@sjtu.edu.cn}}}).}}
\date{}

\begin{document}
\maketitle
\vspace{-1.8em}
\begin{abstract}
We develop a random batch Ewald with prolates (RBEP) method for molecular dynamics (MD) simulations of charged systems. RBEP combines a prolate spheroidal wave function-based decomposition of the Coulomb kernel with random batch importance sampling in Fourier space. The decomposition yields a compactly supported short-range kernel and a smooth long-range kernel with a highly concentrated Fourier representation, while the sampling strategy further reduces the variance of the force estimator. The sampling distribution is chosen to capture the leading low-frequency force contributions in a charge-neutral periodic system. We prove that the force estimator is unbiased, derive bounds on its variance, and analyze the convergence of RBEP-based MD. We also propose a formula that predicts the force variance from the kernel spectrum and the charge fluctuations. RBEP achieves $O(N)$ computational complexity per time step without communication-intensive fast Fourier transforms. Numerical experiments on bulk water and concentrated electrolyte systems show that RBEP reduces the stochastic-force variance by approximately a factor of four relative to the standard random batch Ewald method at the same batch size. RBEP also captures the main structural properties of these systems. Performance tests on systems with more than one million atoms and on up to 2048 CPU cores demonstrate linear scaling with system size and good parallel scalability. These results show that RBEP is a promising approach to accurate and scalable MD simulations of systems with long-range interactions.
\end{abstract}
\begin{quote}

\end{quote}

\section{Introduction}

Molecular dynamics (MD) simulations are widely used to investigate the structural, dynamical, and thermodynamic properties of atomistic systems, including proteins and energy materials~\cite{allen2017computer,frenkel2023understanding,karplus2002molecular}. A major computational cost in large-scale MD arises from long-range electrostatic interactions. These interactions play a central role in molecular organization, charge correlations, and dielectric response, directly affecting the stability and transport properties of charged and polar systems~\cite{levin2002electrostatic,honig1995classical}. Neglecting electrostatics or inaccurately treating its long-range contributions can substantially distort predicted equilibrium and dynamical properties~\cite{sagui1999molecular}. Accurate and efficient electrostatic solvers are therefore essential for reliable large-scale MD simulations.

Many fast algorithms have been developed to reduce this computational cost. The classical Ewald method splits the singular and slowly decaying Coulomb kernel into a short-range contribution evaluated directly in real space and a smooth long-range contribution evaluated in Fourier space~\cite{ewald1921,hu2014infinite}. Balancing the computational cost of the two contributions yields $O(N^{3/2})$ complexity. Mesh-based methods, including particle-mesh Ewald (PME) and particle-particle particle-mesh (PPPM) accelerate the Fourier-space calculation using fast Fourier transforms (FFTs), reducing the complexity to $O(N\log N)$~\cite{darden1993pme,essmann1995spme,deserno1998mesh,lindbo2011spectral}. Tree-based algorithms~\cite{barnes1986hierarchical}, such as the fast multipole method (FMM)~\cite{greengard1987fast,cheng1999fast}, provide another approach, achieving $O(N)$ complexity at fixed accuracy and accommodating highly inhomogeneous particle distributions~\cite{carrier1988fast,pouransari2015optimizing}. FFT-based mesh methods are widely used in MD packages such as LAMMPS and GROMACS~\cite{thompson2022lammps,abraham2015gromacs}, but their strong scaling can be limited by communication cost on large parallel systems~\cite{arnold2013comparison}. In particular, distributed three-dimensional FFTs require global data redistributions between successive one-dimensional transforms, creating a communication bottleneck as the number of processors increases~\cite{ayala2021scalability}.

The random batch Ewald (RBE)~\cite{jin2021rbe} provides a mesh-free approach with reduced computational and communication costs of Coulomb interactions. Originally developed for NVT simulations, RBE replaces the full Fourier-space summation with a random batch importance sampling of Fourier modes, achieving $O(N)$ complexity without FFTs. It has since been extended to NPT~\cite{liang2022rbenpt} and NVE~\cite{liang2024energystable} ensembles, confined quasi-2D systems~\cite{gan2025rbe2d,gan2025fast}, and constant-potential simulations~\cite{gao2026symmetry}. Building on RBE, the random batch sum-of-Gaussians (RBSOG) method~\cite{liang2023rbsog} improves sampling efficiency by replacing the classical Ewald splitting with a sum-of-Gaussians (SOG) decomposition~\cite{predescu2020useries,liang2025useries} and applying importance sampling to its long-range component, reducing the force variance by approximately a factor of two relative to RBE. The accuracy and efficiency of these random batch methods depend strongly on the stochastic force variance, while reducing this variance through larger batches increases both computational and communication costs. Further variance reduction at fixed batch size therefore calls for improved kernel decompositions and sampling strategies tailored to force estimation.

In this work, we develop a random batch Ewald with prolates (RBEP) method that combines a prolate spheroidal wave function (PSWF)-based Coulomb decomposition with Fourier-space importance sampling to reduce stochastic force variance. Building on recent PSWF-based kernel decompositions~\cite{jiang2025dual,liang2026esp,liang2026espnpt}, we use the first PSWF of order zero to split the Coulomb interaction into a compactly supported short-range kernel and a smooth long-range kernel. The space--frequency concentration of PSWFs~\cite{slepian1983comments,osipov2013prolate} yields a highly concentrated Fourier representation of the long-range component. Because the PSWF spectral profile also captures the radial dependence of the leading low-frequency force in a charge-neutral system, we approximate the long-range force by sampling Fourier modes in proportion to this profile with an independence Metropolis--Hastings sampler. This combination retains $O(N)$ complexity per time step at fixed batch size and avoids FFTs. We prove that the resulting estimator is unbiased, derive variance bounds that account for the sampler correlations, and analyze finite-time convergence under regularity assumptions. We also propose a predictive variance formula that separates the kernel coefficient from the charge fluctuations weighted by the kernel spectrum. Numerical experiments on bulk water and concentrated LiTFSI electrolyte systems demonstrate the accuracy, efficiency, and scalability of RBEP. At the same real-space cutoff and batch size, RBEP reduces the force variance by approximately a factor of four relative to RBE, consistent with the variance formula. These results show that RBEP is a promising approach to accurate and scalable MD simulations of long-range systems.

The remainder of this paper is organized as follows. Section~\ref{sec:split} introduces the PSWF-based kernel decomposition. Section~\ref{sec:algorithm} develops the RBEP formulation and sampling strategy. Section~\ref{sec:analysis} presents the error and complexity analysis. Section~\ref{sec:numerics} reports the numerical results. Concluding remarks are given in Section~\ref{sec:conclusion}.

\section{Electrostatic model and PSWF-based kernel splitting}
\label{sec:split}

Consider a charge-neutral system consisting of $N$ particles with
positions $\{\bm r_i\}_{i=1}^N$ and charges $\{q_i\}_{i=1}^N$ in a
three-dimensional periodic cell $\Omega$ of volume $V$. For simplicity,
we first consider a cubic cell of side length $L$, so that $V=L^3$.
Charge neutrality requires
\begin{equation}
    \sum_{i=1}^N q_i = 0.
    \label{eq:neutrality}
\end{equation}
The Coulomb energy is represented by the lattice sum
\begin{equation}
    U
    =
    \frac12
    \sum_{\bm n\in\mathbb Z^3}^{\prime}
    \sum_{i,j=1}^{N}
    \frac{q_iq_j}{|\bm r_{ij}+\bm nL|},
    \qquad
    \bm r_{ij}:=\bm r_i-\bm r_j,
    \label{eq:coulomb-energy}
\end{equation}
where the prime indicates that the term $i=j$ and $\bm n=\bm0$ is
excluded. The lattice sum in Eq.~\eqref{eq:coulomb-energy} is
conditionally convergent, and its value depends on the summation
order. Throughout this work, the lattice sum is understood under
conducting (tin-foil) boundary conditions; other infinite-boundary
conventions are discussed in Ref.~\cite{hu2014infinite}. The force on
particle $i$ is
\begin{equation}
    \bm F_i
    =
    -\nabla_{\bm r_i}U
    =
    q_i
    \sum_{\bm n\in\mathbb Z^3}
    \sum_{j=1}^{N}{}^{\prime}
    q_j
    \frac{\bm r_{ij}+\bm nL}
    {|\bm r_{ij}+\bm nL|^3}.
    \label{eq:force-def}
\end{equation}
Accurate and efficient evaluation of Eq.~\eqref{eq:force-def} is essential for MD simulations of charged systems, because forces enter the equations of motion directly.

Next, we introduce the PSWF-based splitting of the Coulomb kernel. Let $\psi_0^a$ denote the first PSWF of order zero with parameter $a>0$. It is the eigenfunction corresponding to the largest-magnitude eigenvalue $\lambda_0$ of the finite Fourier operator
\begin{equation}
    \mathcal{F}_a[f](x)
    =
    \int_{-1}^{1}
    f(t)e^{iaxt}\,dt,
    \qquad
    x\in[-1,1].
    \label{eq:pswf-op}
\end{equation}
$\psi_0^a$ is real and even, can be taken to be nonnegative on $[-1,1]$, and is normalized to unit $L^2$ norm on $[-1,1]$. A key property of
$\psi_0^a$ is its optimal space--frequency concentration: among
functions supported on $[-1,1]$, $\psi_0^a$ maximizes the fraction of Fourier energy concentrated in the band $[-a,a]$~\cite{slepian1983comments,osipov2013prolate}. This concentration property enables the long-range kernel constructed below to admit a highly efficient Fourier-space representation. For a fixed real-space cutoff radius $r_c>0$, let us define
\begin{equation}
    C_0
    :=
    \int_0^1\psi_0^a(x)\,dx,
    \label{eq:C0}
\end{equation}
and
\begin{equation}
    \phi_a(r)
    =
    \frac{1}{C_0}
    \int_0^{r/r_c}\psi_0^a(x)\,dx,
    \qquad
    0\le r\le r_c.
    \label{eq:phi}
\end{equation}
For $r>r_c$, we set $\phi_a(r)=1$. The Coulomb kernel is then
decomposed as
\begin{equation}
    \frac1r
    =
    \Nker(r)+\Fker(r),
    \label{eq:split}
\end{equation}
where
\begin{equation}
    \Nker(r)
    =
    \begin{cases}
        \dfrac{1-\phi_a(r)}{r},
        & 0<r\le r_c,\\[1.2ex]
        0,
        & r>r_c,
    \end{cases}
    \label{eq:near-kernel}
\end{equation}
and
\begin{equation}
    \Fker(r)
    =
    \frac{\phi_a(r)}{r}.
    \label{eq:far-kernel}
\end{equation}
The short-range kernel $\Nker$ retains the Coulomb singularity and
is compactly supported in $[0,r_c]$. In contrast, the long-range kernel
$\Fker$ is nonsingular at the origin, since
\begin{equation}
    \Fker(0)
    :=
    \lim_{r\to0}\Fker(r)
    =
    \frac{\psi_0^a(0)}{C_0r_c}.
    \label{eq:far-origin}
\end{equation}
Moreover, $\phi_a(r_c)=1$ and hence $\Nker(r_c)=0$, so that the short-range potential vanishes continuously at the cutoff without any shift and switching. This differs from the
conventional Gaussian Ewald splitting, whose short-range kernel
generally remains nonzero at a finite cutoff~\cite{leimkuhler2015molecular}. For the PSWF long-range kernel, the Fourier transform is
\cite{liang2026esp,liang2026espnpt}
\begin{equation}
    \widehat{\Fker}(\bm k)
    =
    \frac{2\pi\lambda_0}{C_0}
    \frac{\psi_0^a(|\bm k|r_c/a)}
    {|\bm k|^2},
    \qquad
    \bm k\ne\bm0.
    \label{eq:pswf-fourier}
\end{equation}
For a prescribed tolerance $\varepsilon$, the parameter $a$ is chosen such that $\psi_0^a(1)=\varepsilon$, so that the PSWF profile in Eq.~\eqref{eq:pswf-fourier} decays to $\varepsilon$ at the band edge $|\bm k|=a/r_c$. In the high-accuracy regime, this leads to the asymptotic scaling
\begin{equation}
    a \sim \log(1/\varepsilon).
\end{equation}
This scaling can be compared directly with the conventional Gaussian Ewald splitting. When the real- and Fourier-space truncation errors are balanced, the PSWF splitting requires
\begin{equation}
    K_{\max}
    =
    a/r_c
    \sim
    \log(1/\varepsilon)/r_c,
    \label{eq:pswf-kmax}
\end{equation}
whereas the Gaussian Ewald splitting requires
\begin{equation}
K_{\max}\sim2\log(1/\varepsilon)/r_c.
\label{eq:ewald-bandwidth}
\end{equation}
Hence, at high accuracy, the PSWF splitting reduces the required Fourier bandwidth by approximately a factor of two relative to the Gaussian Ewald splitting. In three dimensions, this corresponds to an approximately eightfold reduction in the number of Fourier modes. In the following sections, we show how these advantages carry over to the random batch formulation, leading to reduced force variance and improved parallel efficiency.

\section{Random batch Ewald with prolates}
\label{sec:algorithm}

In this section, we develop the RBEP method for electrostatic
calculations in MD simulations. We first present the Fourier
representation of the long-range force based on the PSWF
decomposition, then introduce the random batch importance sampling strategy and describe the implementation details.

\subsection{Fourier expansion of the long-range force}
\label{sec:rb-formulation}

Applying the PSWF decomposition in Eq.~\eqref{eq:split} to the Coulomb energy in Eq.~\eqref{eq:coulomb-energy} gives the splitting
\begin{equation}
    U
    =
    U_{\Nker}+U_{\Fker},
    \label{eq:rbep-energy-split}
\end{equation}
where the short- and long-range energies are
\begin{align}
    U_{\Nker}
    &=
    \frac{1}{2}
    \sum_{\bm n\in\mathbb Z^3}^{\prime}
    \sum_{i,j=1}^{N}
    q_iq_j\Nker\!\left(|\bm r_{ij}+\bm nL|\right)
    \label{eq:rbep-near-energy}
\end{align}
and
\begin{align}
    U_{\Fker}
    &=
    \frac{1}{2}
    \sum_{\bm n\in\mathbb Z^3}^{\prime}
    \sum_{i,j=1}^{N}
    q_iq_j\Fker\!\left(|\bm r_{ij}+\bm nL|\right),
    \label{eq:rbep-long-energy-real}
\end{align}
respectively. As in Eq.~\eqref{eq:coulomb-energy}, the prime excludes the term $i=j$ and $\bm n=\bm0$. Since $\Nker$
is compactly supported in $[0,r_c]$, the short-range contribution
is evaluated in real space using only particle pairs within the
cutoff. Differentiating Eq.~\eqref{eq:rbep-near-energy} yields
\begin{align}
    \bm F_{\Nker,i}
    &=
    -\nabla_{\bm r_i}U_{\Nker}
    =
    \sum_{j\in\mathcal I(i)}
    q_iq_j H_a(r_{ij})
    \frac{\bm r_{ij}}{r_{ij}^3}, \qquad 0<r_{ij}<r_c,
    \label{eq:near-force}
\end{align}
where
\begin{align}
    H_a(r)
    &:=
    1-\phi_a(r)
    +\frac{r}{C_0r_c}\psi_0^a(r/r_c),
    \label{eq:Hc}
\end{align}
and $\mathcal I(i)$ indexes the nonself particle images within
$r_c$. For fixed $r_c$, this contribution is evaluated
in $O(N)$ work using a neighbor list.

To evaluate the long-range energy and its force contribution, we use the Fourier transform pair
\begin{equation}
    \begin{aligned}
        \widehat f(\bm k)
        &:=
        \int_{\mathbb R^3}
        f(\bm r)e^{-i\bm k\cdot\bm r}\,d\bm r,\quad\,
        f(\bm r)
        &=
        \frac{1}{(2\pi)^3}
        \int_{\mathbb R^3}
        \widehat f(\bm k)e^{i\bm k\cdot\bm r}\,d\bm k.
    \end{aligned}
    \label{eq:rbep-fourier-pair}
\end{equation}
For a sufficiently regular and rapidly decaying function, the
Poisson summation formula gives
\begin{equation}
    \sum_{\bm n\in\mathbb Z^3}
    f(\bm r+\bm nL)
    =
    \frac{1}{V}
    \sum_{\bm k}
    \widehat f(\bm k)e^{i\bm k\cdot\bm r},
    \qquad
    \bm k=\frac{2\pi}{L}\bm m,\quad
    \bm m\in\mathbb Z^3.
    \label{eq:rbep-poisson}
\end{equation}
Applying Eq.~\eqref{eq:rbep-poisson} to the regularized lattice
sum in Eq.~\eqref{eq:rbep-long-energy-real} yields
\begin{equation}
    U_{\Fker}
    =
    \frac{1}{2V}
    \sum_{\bm k\ne\bm0}
    \widehat{\Fker}(k)|\rho(\bm k)|^2
    -
    \frac{\Fker(0)}{2}\sum_{j=1}^{N}q_j^2,
    \qquad k=|\bm k|,
    \label{eq:rbep-long-energy}
\end{equation}
where
\begin{equation}
\rho(\bm k):=\sum_{j=1}^{N}q_j e^{i\bm k\cdot\bm r_j}
\label{eq:rho}
\end{equation}
denotes the charge structure factor. Here, the zero mode is omitted under the conducting boundary condition specified in
Section~\ref{sec:split}. The last term removes the self interaction with $i=j$ and $\bm n=\bm0$ and is independent of the particle positions. Differentiating Eq.~\eqref{eq:rbep-long-energy} gives the long-range force
\begin{equation}
    \bm F_{\Fker,i}
    =
    -\nabla_{\bm r_i}U_{\Fker}
    =
    -\frac{q_i}{V}
    \sum_{\bm k\ne\bm0}
    \widehat{\Fker}(k)\,\bm k\,
    \operatorname{Im}\!\left[
        e^{-i\bm k\cdot\bm r_i}\rho(\bm k)
    \right].
    \label{eq:far-force-full}
\end{equation}
The frequency concentration of the first PSWF makes the
spectrum in Eq.~\eqref{eq:far-force-full} strongly concentrated
in the range $kr_c\le a$. With $a$ chosen for the prescribed
accuracy as described in Section~\ref{sec:split}, we therefore truncate the Fourier sum at $K_c=a/r_c$ and define the retained mode set
\begin{equation}
    \Kset_c
    :=
    \left\{
        \bm k=\frac{2\pi}{L}\bm m:
        \bm m\in\mathbb Z^3,\;
        0<|\bm k|\le K_c
    \right\}.
    \label{eq:Kset}
\end{equation}
The truncated force $\bm F_{\Fker,i}^{c}$ is obtained by
restricting the sum in Eq.~\eqref{eq:far-force-full} to the
finite set $\Kset_c$.

Direct evaluation of the truncated Fourier sum requires
$O(N|\Kset_c|)$ work, where $|\Kset_c|$ denotes the number of
retained Fourier modes. At fixed particle density and splitting
parameters, $|\Kset_c|=O(N)$, giving $O(N^2)$ complexity.
Allowing $r_c$ to vary with $N$ and balancing the real- and
Fourier-space costs yields $O(N^{3/2})$ complexity at fixed
$a$, as in conventional Ewald summation~\cite{kolafa1992cutoff}.
Particle-mesh methods reduce the complexity to $O(N\log N)$
by spreading charges onto a uniform grid and evaluating the
long-range convolution using FFTs~\cite{liang2026esp}.
However, the global data redistributions required by distributed
FFTs can limit strong scaling on high-performance
clusters~\cite{ayala2021scalability}. In the next subsection,
we introduce a random batch importance sampling method to
reduce these costs.

\subsection{Random batch importance sampling}
\label{sec:force-sampling}

We develop a random batch importance sampling scheme for the PSWF Fourier representation. We first present the general random batch formulation~\cite{jin2021rbe,liang2023rbsog}, then derive the sampling measure used in RBEP.

Let $p(\bm k)$ be a probability distribution on $\Kset_c$ satisfying
\begin{equation}
    p(\bm k)>0,
    \qquad
    \sum_{\bm k\in\Kset_c}p(\bm k)=1.
    \label{eq:p-general}
\end{equation}
At a fixed particle configuration, the truncated force can be
written as
\begin{equation}
    \bm F_{\Fker,i}^{c}
    =
    -\frac{q_i}{V}
    \E_p\!\left[
        \frac{\widehat{\Fker}(k)}{p(\bm k)}
        \bm k\,
        \operatorname{Im}\!\left[
            e^{-i\bm k\cdot\bm r_i}\rho(\bm k)
        \right]
    \right].
    \label{eq:expectation}
\end{equation}
Drawing $P$ modes independently with replacement,
$\{\bm k_\ell\}_{\ell=1}^{P}\sim p$, gives an unbiased estimator of
$\bm F_{\Fker,i}^{c}$:
\begin{equation}
    \bm F_{\Fker,i}^{c}\approx \widetilde{\bm F}_{\Fker,i}
    =
    -\frac{q_i}{PV}
    \sum_{\ell=1}^{P}
    \frac{\widehat{\Fker}(k_\ell)}{p(\bm k_\ell)}
    \bm k_\ell\,
    \operatorname{Im}\!\left[
        e^{-i\bm k_\ell\cdot\bm r_i}\rho(\bm k_\ell)
    \right],
    \label{eq:general-estimator}
\end{equation}
where $k_\ell=|\bm k_\ell|$. The choice of $p$ determines the estimator variance. Since the first PSWF is positive on $[-1,1]$ under the chosen
normalization, Eq.~\eqref{eq:pswf-fourier} gives
$\widehat{\Fker}(k)>0$ for every $\bm k\in\Kset_c$.
We use the PSWF spectral profile as the sampling weight:
\begin{equation}
p(\bm k):=\frac{k^2\widehat{\Fker}(k)}{S_c},\qquad
S_c:=\sum_{\bm k\in\Kset_c}k^2\widehat{\Fker}(k).
\label{eq:force-sampling-general}
\end{equation}
By Eq.~\eqref{eq:pswf-fourier}, $p(\bm k)\propto\psi_0^a(kr_c/a)$. Substituting this distribution into Eq.~\eqref{eq:general-estimator} gives
\begin{equation}
\widetilde{\bm F}_{\Fker,i}=-\frac{q_iS_c}{PV}\sum_{\ell=1}^{P}
\frac{\bm k_\ell}{k_\ell^2}\operatorname{Im}\!\left[e^{-i\bm k_\ell\cdot\bm r_i}\rho(\bm k_\ell)\right].
\label{eq:rbesp-estimator}
\end{equation}
At each time step, a new batch of $P$ modes is drawn, and $\widetilde{\bm F}_{\Fker,i}$ is used in place of $\bm F_{\Fker,i}^{c}$.

The choice in Eq.~\eqref{eq:force-sampling-general} is
motivated by the low-frequency behavior of the Fourier force,
which is particularly important for Coulomb interactions under
periodic boundary conditions. Suppose that the particles form
charge-neutral groups, such as molecules, with centers $\bm R_g$ and
internal displacements $\bm d_j=\bm r_j-\bm R_g$ for $j\in g$.
Expanding $e^{i\bm k\cdot\bm d_j}$ within each group gives, to leading
order in $k|\bm d_j|$,
\begin{equation}
\rho(\bm k)
=
\sum_g e^{i\bm k\cdot\bm R_g}
\sum_{j\in g}q_je^{i\bm k\cdot\bm d_j}
\approx
i\sum_g(\bm k\cdot\bm\mu_g)\,e^{i\bm k\cdot\bm R_g},
\label{eq:low-k-neutrality}
\end{equation}
where $\bm\mu_g=\sum_{j\in g}q_j\bm d_j$ is the dipole moment of group
$g$. The structure factor is thus $k$ times the Fourier amplitude of
the dipole density, which remains finite as $k\to0$. For mobile ions,
perfect screening likewise makes the charge fluctuations vanish
linearly in $k$ at long wavelengths~\cite{stillinger1968general}.
Combining this scaling with Eq.~\eqref{eq:pswf-fourier}, the
magnitude of each term in the Fourier force has the low-frequency
radial dependence
\begin{equation}
\left|\widehat{\Fker}(k)\bm k\,
\operatorname{Im}\!\left[
e^{-i\bm k\cdot\bm r_i}\rho(\bm k)
\right]\right|
\propto
k^2\widehat{\Fker}(k)
\propto
\psi_0^a(kr_c/a).
\label{eq:low-k-force-profile}
\end{equation}
An importance-sampling estimator with term magnitudes $g(\bm k)$ has
the second moment $\sum_{\bm k}g(\bm k)^2/p(\bm k)$, which by the
Cauchy--Schwarz inequality is minimized by $p\propto g$. Within
the class of radial sampling laws, this low-frequency amplitude
therefore gives $p(\bm k)\propto\psi_0^a(kr_c/a)$, precisely the
distribution in Eq.~\eqref{eq:force-sampling-general}.
This low-frequency result motivates the sampling strategy
used in RBEP. Section~\ref{subsec:kernel-variance} analyzes how the
choice of kernel affects the force variance under this sampling law.

To draw Fourier modes from $p$ when evaluating
$\widetilde{\bm{F}}_{\mathcal{F},i}$, we use an independence
Metropolis--Hastings (MH)
algorithm~\cite{Hastings1970MonteCarlo,liu1996metropolized}.
In integer coordinates $\bm m=L\bm k/(2\pi)$, the target distribution is
\begin{align}
    p(\bm m)
    &\propto
    \psi_0^a\!\left(2\pi|\bm m|r_c/(La)\right),
    \qquad
    \bm m\in\mathcal A:=\left\{\bm m\in\mathbb Z^3:\,
    0<|\bm m|\le\frac{La}{2\pi r_c}\right\}.
    \label{eq:target-m}
\end{align}
Each candidate is generated componentwise as
$m^\ast_\xi=\operatorname{round}(sZ_\xi)$, where $Z_\xi\sim\mathcal N(0,1)$
are independent, and the width
$s=La/\bigl(2\pi r_c\sqrt{2\log(1/\varepsilon)}\bigr)$ is chosen so that
the Gaussian envelope decays to $\varepsilon$ at the band edge $k=K_c$.
The resulting proposal probability is
\begin{equation}
    h(\bm m)=\prod_{\xi\in\{x,y,z\}}
    \left[\Phi\!\left(\frac{m_\xi+1/2}{s}\right)
    -\Phi\!\left(\frac{m_\xi-1/2}{s}\right)\right],
    \label{eq:proposal}
\end{equation}
where $\Phi$ is the standard normal distribution function. Candidates
falling outside $\mathcal A$ are redrawn, so that the effective proposal
is $h_{\mathcal A}=h/h(\mathcal A)$ restricted to $\mathcal A$. Each
candidate is then accepted with probability
\begin{equation}
    \alpha_{\mathrm{MH}}(\bm m,\bm m^\ast)
    =
    \min\!\left\{1,\frac{w(\bm m^\ast)}{w(\bm m)}\right\},
    \qquad
    w(\bm m):=\frac{p(\bm m)}{h_{\mathcal A}(\bm m)},
    \label{eq:mh}
\end{equation}
where the normalization constants cancel. If the candidate is rejected, the chain stays at the current state. Each batch starts from an exact draw from $p$, obtained from a cumulative table over one octant of $\mathcal A$, so no burn-in is needed. We then keep
every $D$th state of the chain until $P$ modes are collected, with $D=5$ in all experiments. With $r_c=10\,\text{\AA}$ and $\varepsilon=10^{-3}$, the
acceptance rate stays between $84\%$ and $88\%$ for box lengths from $30$ to $210\,\text{\AA}$.

The full RBEP force for particle $i$ is given by
\begin{equation}
    \widetilde{\bm F}_i
    =
    \bm F_{\Nker,i}+\widetilde{\bm F}_{\Fker,i}.
    \label{eq:full-rbesp-force}
\end{equation}
Once $S_c$ is precomputed, the Fourier calculation requires no PSWF evaluations. All particles share the same batch of $P$ modes, so the sampled structure factors are computed once and reused for every particle. The Fourier calculation therefore requires $O(PN)$ work. Together with the short-range calculation using neighbor lists, this gives $O(N)$ work per time step for fixed $P$ and a bounded average neighbor count. The unbiasedness and variance bounds of the Fourier-force estimator are established in Section~\ref{sec:analysis}. Algorithm~\ref{alg:rbesp} summarizes the MD procedure. The  parallel implementation is described in the next subsection.

\subsection{Implementation details}
\label{sec:implementation}
We implement RBEP in LAMMPS~\cite{thompson2022lammps}, combining MPI parallelism across ranks with AVX-512 vectorization within each rank. The short-range force is evaluated by table lookup, and the long-range force requires a single global reduction of the $P$ sampled structure factors. Details of the two parts are given below.

\paragraph{Short-range evaluation.}
For Eq.~\eqref{eq:near-force}, the radial coefficient
$H_a(r)/r^3$ is evaluated by a local expansion and table lookup,
with an inner cutoff $0<r_{\mathrm{in}}<r_c$.
For $r\le r_{\mathrm{in}}$, we compute $r^{-3}$ directly
and approximate the smooth correction $(H_a(r)-1)/r^3$
by a Taylor polynomial in $r^2$.
For $r_{\mathrm{in}}<r<r_c$, we tabulate $H_a(r)/r^3$
as a function of $r^2$ and apply cubic-spline interpolation,
using a bitmask-based index to locate the table interval~\cite{wolff1999tabulated}.
The PSWF constants $C_0$ and $\lambda_0$, Taylor coefficients,
and spline coefficients are precomputed; the expansion order
and table resolution are chosen to meet the required force
accuracy. Multiplication by $q_iq_j\bm r_{ij}$ then gives
the pair force without PSWF evaluations or numerical
integration in the pair loop. The three-dimensional domain decomposition, neighbor lists,
and ghost-particle communication follow
LAMMPS~\cite{thompson2022lammps}.

\paragraph{Parallel implementation.}
Following Ref.~\cite{liang2022superscalability}, the MPI ranks prepare
batches of $P$ modes in parallel. The ranks take turns
supplying the common batch, overlapping its nonblocking broadcast with
the current force evaluation. Each rank computes the local charge structure factors
\begin{align}
    \rho_s(\bm k_\ell)
    &=
    \sum_{j\in\mathcal I_s}
    q_j e^{i\bm k_\ell\cdot\bm r_j}
    \label{eq:local-rho}
\end{align}
where $\mathcal I_s$ contains the particles owned by rank $s$.
A single all-reduction gives the global structure factors
\begin{align}
    \rho(\bm k_\ell)
    &=
    \sum_s\rho_s(\bm k_\ell),
    \qquad \ell=1,\ldots,P.
    \label{eq:global-rho}
\end{align}
Each rank then evaluates Eq.~\eqref{eq:rbesp-estimator} for its owned
particles. Both the structure-factor and force calculations are
vectorized over the Fourier modes.

\begin{algorithm}[!htbp]
\caption{Random batch Ewald with prolates algorithm}
\label{alg:rbesp}
\begin{algorithmic}[1]
\STATE Choose the real-space cutoff $r_c$, deterministic
tolerance $\varepsilon$, batch size $P$, time step $\Delta t$,
and total number of steps $N_T$.
Determine the PSWF parameter $a$ and set $K_c=a/r_c$.
Initialize particle positions, velocities, and charges.
\STATE Precompute $S_c$
and initialize the MH samplers as described in
Section~\ref{sec:force-sampling}.
\FOR{$n=1,\ldots,N_T$}
\STATE Integrate Newton's equations over $\Delta t$ using
the chosen integrator and thermostat.
Whenever forces are required, obtain a common batch of
$P$ Fourier modes from $p$ using the MH procedure,
evaluate $\bm F_{\Nker,i}$ from Eq.~\eqref{eq:near-force}
and $\widetilde{\bm F}_{\Fker,i}$ from
Eq.~\eqref{eq:rbesp-estimator}, and use
$\widetilde{\bm F}_i
=\bm F_{\Nker,i}+\widetilde{\bm F}_{\Fker,i}$
in the equations of motion.
\ENDFOR
\end{algorithmic}
\end{algorithm}

\section{Error and complexity analysis}
\label{sec:analysis}
In this section, we analyze the error and computational complexity of
the RBEP method. We first show that the random batch approximation of
the long-range force is unbiased, analyze its variance, and estimate
the Fourier truncation error. We then examine how the variance depends
on the kernel splitting and the system size, and derive a formula that
predicts it directly from a particle configuration. Finally, we discuss
the convergence and computational complexity of RBEP-based MD
simulations.

\subsection{Variance and truncation error}\label{subsec::unbias}
Define the fluctuation of the random batch approximation for the long-range force on particle $i$ by
\begin{equation}
 \bm\Xi_i
 :=\widetilde{\bm F}_{\Fker,i}-\bm F_{\Fker,i}^{c}.
 \label{eq:Xi}
\end{equation}
Then we have
\begin{equation}
 \widetilde{\bm F}_{\Fker,i}-\bm F_{\Fker,i}
 =\bm\Xi_i+
 \left(\bm F_{\Fker,i}^{c}-\bm F_{\Fker,i}\right),
 \label{eq:error-decomp}
\end{equation}
where the first term is the random batch fluctuation and the second is the deterministic Fourier truncation error. We analyze the two terms separately.
\begin{lemma}[Unbiasedness and variance]\label{lemma:4.1}
The estimator $\widetilde{\bm F}_{\Fker,i}$ in Eq.~\eqref{eq:general-estimator} is unbiased,
\begin{equation}
 \E\bm\Xi_i=\bm 0,
 \label{eq:unbiased}
\end{equation}
and its variance is
\begin{equation}
 \E|\bm\Xi_i|^2
 =\frac1P\left[
 \frac{q_i^2}{V^2}
 \sum_{\bm k\in\Kset_c}
 \frac{k^2\widehat{\Fker}(k)^2}{p(\bm k)}
 \left|\operatorname{Im}\!\left[e^{-i\bm k\cdot\bm r_i}\rho(\bm k)\right]\right|^2
 -|\bm F_{\Fker,i}^{c}|^2
 \right].
 \label{eq:exact-variance}
\end{equation}
\end{lemma}

\begin{proof}
Define
\begin{equation}
 \bm X_i(\bm k)
 =-\frac{q_i}{V}
 \frac{\widehat{\Fker}(k)}{p(\bm k)}
 \bm k\,\operatorname{Im}\!\left[e^{-i\bm k\cdot\bm r_i}\rho(\bm k)\right].
 \label{eq:Xik}
\end{equation}
Then
\begin{equation}
\widetilde{\bm F}_{\Fker,i}=P^{-1}\sum\limits_{\ell=1}^{P}\bm X_i(\bm k_\ell),
\end{equation}
and, by Eq.~\eqref{eq:expectation}, $\E\bm X_i=\bm F_{\Fker,i}^{c}$. This gives \eqref{eq:unbiased}. Since the modes are drawn independently,
\begin{equation}
\begin{aligned}
 \E|\bm\Xi_i|^2
 &=\frac1P\left(
 \E|\bm X_i|^2-|\E\bm X_i|^2
 \right)\\
 &=\frac{1}{P}\left[\frac{q_i^2}{V^2}
 \sum_{\bm k\in\Kset_c}
 \frac{k^2\widehat{\Fker}(k)^2}{p(\bm k)}
 \left|\operatorname{Im}\!\left[e^{-i\bm k\cdot\bm r_i}\rho(\bm k)\right]\right|^2-\left|\bm{F}_{\mathcal{F},i}^{c}\right|^2\right],
\end{aligned}
\end{equation}
which proves \eqref{eq:exact-variance}.
\end{proof}
Lemma~\ref{lemma:4.1} shows that the random batch approximation is
consistent and that its variance scales as $P^{-1}$ for independently
drawn modes. The following theorem extends these results to the MH
sampler. The estimator remains unbiased, and its variance increases by
at most a factor that is independent of the configuration.

\begin{theorem}[MH correlation]\label{thm:mh-correlation}
Suppose that the batch is generated by the MH sampler of
Section~\ref{sec:force-sampling} with thinning $D$. Let
$w^\ast:=\max_{\bm m\in\mathcal A}w(\bm m)$ and $\lambda:=1-1/w^\ast$.
Then the force estimator remains unbiased, $\E\bm\Xi_i=\bm 0$, and its
variance satisfies
\begin{equation}
 \E|\bm\Xi_i|^2
 \le
 \kappa_D\,\E|\bm\Xi_i^{\mathrm{iid}}|^2,
 \qquad
 \kappa_D:=\frac{1+\lambda^D}{1-\lambda^D},
 \label{eq:mh-variance}
\end{equation}
where $\E|\bm\Xi_i^{\mathrm{iid}}|^2$ is given by
Eq.~\eqref{eq:exact-variance}.
\end{theorem}

\begin{proof}
Let $K(\bm m,\bm m')$ denote the MH transition kernel on $\mathcal A$.
For $\bm m\ne\bm m'$,
\begin{equation*}
\begin{aligned}
 p(\bm m)K(\bm m,\bm m')
 &=p(\bm m)h_{\mathcal A}(\bm m')
 \min\!\left\{1,\frac{w(\bm m')}{w(\bm m)}\right\}\\
 &=\min\bigl\{p(\bm m)h_{\mathcal A}(\bm m'),\,
 p(\bm m')h_{\mathcal A}(\bm m)\bigr\},
\end{aligned}
\end{equation*}
which is symmetric in $(\bm m,\bm m')$. Hence $K$ satisfies detailed
balance with respect to $p$, and $p$ is invariant under $K$. Because the
chain is initialized with an exact draw from $p$, each retained state
$\bm k_\ell$ is distributed according to $p$, and the joint distribution
of $(\bm k_\ell,\bm k_{\ell+j})$ depends only on $j$.
Eq.~\eqref{eq:expectation} then gives
$\E\bm X_i(\bm k_\ell)=\bm F_{\Fker,i}^{c}$ for every $\ell$, and hence
$\E\bm\Xi_i=\bm 0$.

Next, detailed balance makes $K$ self-adjoint on $L^2(p)$, equipped
with the inner product
$\langle f,g\rangle_p=\sum_{\bm m\in\mathcal A}p(\bm m)f(\bm m)g(\bm m)$.
We order the states so that $w_1\ge w_2\ge\cdots\ge w_n$, where
$w_k=w(\bm m_k)$ and $n=|\mathcal A|$. Liu~\cite{liu1996metropolized}
showed that the eigenvalues of the independence sampler other than the
unit eigenvalue are
\begin{equation*}
 \lambda_k=\sum_{j\ge k}h_{\mathcal A}(\bm m_j)
 \left(1-\frac{w_j}{w_k}\right),
 \qquad k=1,\ldots,n-1.
\end{equation*}
Since $w_j\le w_k$ for $j\ge k$, each $\lambda_k$ is nonnegative, and
$\lambda_k\le\lambda_1=1-1/w^\ast=\lambda$
(see also~\cite{mengersen1996rates}). Let $\{\varphi_k\}$ be an
$L^2(p)$-orthonormal basis of eigenfunctions for the subspace
orthogonal to the constants. Since $\bm k_{\ell+j}$ is obtained from
$\bm k_\ell$ by $jD$ transitions, every real $f$ with $\E_pf=0$ and
expansion $f=\sum_kc_k\varphi_k$ satisfies
\begin{equation*}
 \E\bigl[f(\bm k_\ell)f(\bm k_{\ell+j})\bigr]
 =\langle f,K^{jD}f\rangle_p
 =\sum_kc_k^2\lambda_k^{jD}
 \in\bigl[0,\lambda^{jD}\E_pf^2\bigr].
\end{equation*}

Finally, we apply this estimate to the mean-zero components
$f_\nu:=X_{i,\nu}-F^{c}_{\Fker,i,\nu}$, $\nu\in\{x,y,z\}$. Using stationarity,
we obtain
\begin{equation*}
\begin{aligned}
 \E|\bm\Xi_i|^2
 &=\sum_{\nu}\E\Bigl[\Bigl(\frac1P\sum_{\ell=1}^{P}f_\nu(\bm k_\ell)\Bigr)^2\Bigr]\\
 &=\sum_\nu\frac{1}{P}\left[\E_pf_\nu^2
 +2\sum_{j=1}^{P-1}\Bigl(1-\frac jP\Bigr)
 \E\bigl[f_\nu(\bm k_1)f_\nu(\bm k_{1+j})\bigr]\right]\\
 &\le\frac{1}{P}\sum_\nu\E_pf_\nu^2
 \left[1+2\sum_{j=1}^{\infty}\lambda^{jD}\right]
 =\frac{1+\lambda^D}{1-\lambda^D}\,
 \frac{\E_p|\bm X_i-\bm F_{\Fker,i}^{c}|^2}{P}.
\end{aligned}
\end{equation*}
By the proof of Lemma~\ref{lemma:4.1}, the last factor equals
$\E|\bm\Xi_i^{\mathrm{iid}}|^2$, which completes the proof.
\end{proof}

The factor $\kappa_D$ depends on neither the configuration nor $P$, and
it is close to one in practice. With the default parameters, $w^\ast$
increases with the box length from $1.43$ at $L=30\,\text{\AA}$ to $1.67$
in the continuum limit. For $D=5$, this gives $\kappa_5\le1.022$ for all
$L\ge30\,\text{\AA}$, so the correlations within an MH batch increase the
variance by at most $2.2\%$. In a test on a 2703-atom water
configuration, the measured ratios of the MH variance to the
independent-sample variance lie between $1.00$ and $1.02$, consistent
with this bound. We therefore consider independently drawn modes in
Section~\ref{subsec:kernel-variance}, and the resulting bounds hold for
the MH sampler up to the factor $\kappa_D$.

We now estimate the Fourier truncation error, the second term in Eq.~\eqref{eq:error-decomp}. As in the conventional error analysis of the Ewald summation~\cite{kolafa1992cutoff,liang2026esperror}, we assume that the particle positions are independent and uniformly distributed in the simulation cell, and denote the average over these positions by $\langle\cdot\rangle$. Fourier orthogonality gives
\begin{equation}
 \delta_{c,i}^2
 :=\left\langle
 |\bm F_{\Fker,i}^{c}-\bm F_{\Fker,i}|^2
 \right\rangle
 =\frac{q_i^2}{V^2}
 \sum_{j\ne i}q_j^2
 \sum_{|\bm k|>K_c}
 k^2\left|\widehat{\Fker}(k)\right|^2.
 \label{eq:truncation-discrete}
\end{equation}
Using the continuum approximation to the Fourier sum and the PSWF concentration eigenvalue
$\mu_0(a):=a\lambda_0^2/(2\pi)$ gives
\begin{align}
 \delta_{c,i}^2
 &\approx
 \frac{4\pi q_i^2}{Vr_c}
 \left(\sum_{j\ne i}q_j^2\right)
 \frac{1-\mu_0(a)}{C_0^2}
 \int_0^1|\psi_0^a(t)|^2\,dt\\
 &=\frac{16\pi q_{i}^2}{Vr_c}\sum_{j\neq i}q_{j}^2ae^{-2a}[1+o(1)], \qquad a\rightarrow\infty.
 \label{eq:truncation-pswf}
 \end{align}
The second line follows from the large-$a$ asymptotics of the PSWFs~\cite{slepian1965some}, and both formulas are derived in Appendix~\ref{app:truncation}. At fixed density and bounded charges, the factor $V^{-1}\sum_{j\ne i}q_j^2$ is bounded. The truncation error $\delta_{c,i}$ therefore does not grow with the system size and decays as $O(\sqrt{a}e^{-a})$.

\subsection{Effect of the kernel splitting on the variance}
\label{subsec:kernel-variance}
In this subsection, we examine how the force variance depends on the
kernel splitting. We first bound the variance by a coefficient that
depends only on the kernel, and show that this bound does not grow with
the system size. We then derive a formula that predicts the variance
directly from a particle configuration, and use it to compare RBE,
RBSOG, and RBEP.

In Eq.~\eqref{eq:exact-variance}, $\widehat{\Fker}(k)$ and $p(\bm k)$ are
determined by the kernel, whereas the particle configuration enters
through the structure-factor term
\begin{equation}
 A_i(\bm k):=\operatorname{Im}\!\left[e^{-i\bm k\cdot\bm r_i}\rho(\bm k)\right].
 \label{eq:structure-term}
\end{equation}
For a long-range kernel $\Fker$ with retained Fourier mode set $\Kset$, we
define the variance-bound coefficient
\begin{equation}
 \Gamma[\Fker]
 :=\frac1{V^2}
 \left(\sum_{\bm k\in\Kset}k^2\widehat{\Fker}(k)\right)
 \left(\sum_{\bm k\in\Kset}\widehat{\Fker}(k)\right).
 \label{eq:Gamma}
\end{equation}
For RBEP, $\Kset=\Kset_c$. The main results of this subsection are
summarized in Theorem~\ref{thm:variance}.
\begin{theorem}[Variance bound]\label{thm:variance}
Let $C:=\max_{\bm k\in\Kset_c}A_i(\bm k)^2$. If the $P$ modes are drawn
independently from the distribution in
Eq.~\eqref{eq:force-sampling-general}, then
\begin{equation}
 \E|\bm\Xi_i|^2\le\frac{Cq_i^2}{P}\Gamma[\Fker].
 \label{eq:variance-Gamma}
\end{equation}
Moreover, consider cubic cells with fixed $N/V$, $r_c$, and $a$, and
assume that the charges are bounded uniformly in $N$. Under the
Debye--H\"uckel (DH) theory,
\begin{equation}
 \E|\bm\Xi_i|^2=O(P^{-1}),
 \label{eq:N-independent}
\end{equation}
with a constant independent of $N$.
\end{theorem}

\begin{proof}
Substituting Eq.~\eqref{eq:force-sampling-general} into Eq.~\eqref{eq:exact-variance} gives
\begin{equation}
 \E|\bm\Xi_i|^2
 =\frac1P\left[
 \frac{q_i^2S_c}{V^2}
 \sum_{\bm k\in\Kset_c}\widehat{\Fker}(k)
 A_i(\bm k)^2
 -|\bm F_{\Fker,i}^{c}|^2
 \right].
 \label{eq:rbep-variance}
\end{equation}
Since $A_i(\bm k)^2\le C$ and $\widehat{\Fker}(k)>0$ on $\Kset_c$,
Eq.~\eqref{eq:variance-Gamma} follows from the definitions of $S_c$ and
$\Gamma[\Fker]$.

We next prove Eq.~\eqref{eq:N-independent}. By the DH
theory~\cite{levin2002electrostatic}, the structure-factor term
$A_i(\bm k)$ in Eq.~\eqref{eq:structure-term} is bounded by a constant
independent of $N$~\cite{jin2021rbe,liang2023rbsog}, and hence $C=O(1)$.
It remains to estimate $\Gamma[\Fker]$. The cutoff $K_c=a/r_c$ is fixed.
Since $\psi_0^a$ is bounded on $[0,1]$, Eq.~\eqref{eq:pswf-fourier} gives
\begin{equation}
k^2\widehat{\Fker}(k)=O(1),\qquad \widehat{\Fker}(k)=O(k^{-2})
\end{equation}
on $\mathcal{K}_{c}$, with constants independent of the cell size. The number of retained modes is $O(V)$, and hence
\begin{equation}
S_c=\sum_{\bm k\in\Kset_c}k^2\widehat{\Fker}(k)=O(V).
\end{equation}
Writing $\bm{k}=2\pi\bm{m}/L$ and grouping integer lattice points into spherical shells gives
\begin{equation}
 \sum_{\bm k\in\Kset_c}\widehat{\Fker}(k)=O\left(L^2\sum_{0<|\bm{m}|\leq LK_{c}/(2\pi)}\frac{1}{|\bm{m}|^2}\right)=O(V).
\end{equation}
Thus both normalized sums in Eq.~\eqref{eq:Gamma} are bounded uniformly
in $N$, so that $\Gamma[\Fker]=O(1)$. Combining this estimate with
Eq.~\eqref{eq:variance-Gamma} and the uniform bounds on the charges and
$C$ proves Eq.~\eqref{eq:N-independent}.
\end{proof}

The coefficient $\Gamma[\Fker]$ describes how the bound in
Theorem~\ref{thm:variance} depends on the kernel. To compare it for different
splittings, we approximate the Fourier sum for sufficiently large periodic
cells by the integral
\begin{equation}
 \frac1V\sum_{\bm k}f(\bm k)
 \approx
 \frac1{(2\pi)^3}\int_{\R^3}f(\bm k)\,d\bm k.
 \label{eq:sum-integral}
\end{equation}
For the PSWF kernel, define the moments
\begin{equation}
 I_m(a):=\int_0^1 t^m\psi_0^a(t)\,dt,
 \qquad m=0,2.
 \label{eq:Im}
\end{equation}
Using Eq.~\eqref{eq:pswf-fourier} with the cutoff $K_c=a/r_c$, we have
\begin{equation}
 \Gamma[\Fker_{\mathrm{PSWF}}]
 \approx
 \left(
 \frac{\lambda_0}{\pi C_0}
 \frac{a^2}{r_c^2}
 \right)^2
 I_0(a)I_2(a)=
 \frac{\lambda_0^2a^4}{\pi^2 r_c^4C_0}
I_2(a),
 \label{eq:pswf-GammaK}
\end{equation}
where $I_0(a)=C_0$. At fixed $a$, this continuum approximation scales
as $r_c^{-4}$. Appendix~\ref{app:continuum} shows that, at a common
real-space cutoff, the PSWF splitting has a smaller coefficient than the
Gaussian Ewald and SOG splittings.

The bound in Eq.~\eqref{eq:variance-Gamma} describes the role of the
kernel, but it replaces $A_i(\bm k)^2$ by its maximum and is too coarse to
predict the variance. We now keep the dependence on $\bm k$ to obtain an
exact formula. For a fixed configuration, define
\[
 A(\bm k):=\frac{1}{N}\sum_{i=1}^N q_i^2 A_i(\bm k)^2,\qquad
 B_{\Fker}:=
 \frac{\sum_{\bm k\in\Kset}\widehat{\Fker}(k) A(\bm k)}
      {\sum_{\bm k\in\Kset}\widehat{\Fker}(k)}.
\]
For each kernel, the $P$ modes are drawn independently from
$p(\bm k)\propto k^2\widehat{\Fker}(k)$. Averaging
Eq.~\eqref{eq:rbep-variance} over particles gives the per-atom force
variance $\overline V_{\Fker}=N^{-1}\sum_i\E|\bm\Xi_i|^2$ in the form
\begin{equation}
 P\overline V_{\Fker}=\Gamma[\Fker]B_{\Fker}-M_{\Fker},\qquad
 M_{\Fker}:=\frac{1}{N}\sum_{i=1}^N|\bm F_{\Fker,i}^{c}|^2.
 \label{eq:configuration-variance}
\end{equation}
Here $\Gamma[\Fker]$ depends only on the kernel for a given cell and mode
set, $B_{\Fker}$ is the average of the charge fluctuations $A(\bm k)$
weighted by the kernel spectrum, and $M_{\Fker}$ is the mean square of the
long-range force. This formula predicts the force variance directly from a
configuration, without random sampling.

We use Eq.~\eqref{eq:configuration-variance} to explain why RBEP has a
smaller variance than RBE and RBSOG. Consider one configuration of 2703
SPC/E water atoms in a cubic cell of side $L=30\,\text{\AA}$, with the
splitting parameters in Appendix~\ref{app:continuum}. The values of
$\Gamma[\Fker]$ and $B_{\Fker}$ for the Ewald splitting are $2.71$ and
$1.56$ times those for the PSWF splitting, and the corresponding ratios for
the SOG splitting are $1.79$ and $1.26$. Both factors are thus smallest for
PSWF, whose Fourier spectrum is concentrated at lower frequencies. This
concentration reduces $\Gamma[\Fker]$ directly through the sums in
Eq.~\eqref{eq:Gamma}. It also reduces $B_{\Fker}$, because the charge
fluctuations are weak at low frequencies. By
Eq.~\eqref{eq:low-k-neutrality}, charge neutrality gives
$A(\bm k)\propto k^2$ at long wavelengths, so $B_{\Fker}$ is approximately
proportional to the average of $k^2$ weighted by $\widehat{\Fker}(k)$. This
average for the Ewald and SOG splittings is $1.49$ and $1.23$ times that for
PSWF, close to the ratios of $B_{\Fker}$. Since $M_{\Fker}$ is less than
$2\%$ of $\Gamma[\Fker]B_{\Fker}$ for each splitting, the variance ratios
are close to the products of the two factors.
Eq.~\eqref{eq:configuration-variance} predicts that the variances of RBE and
RBSOG are $4.27$ and $2.26$ times that of RBEP, in agreement with the
measured ratios in Section~\ref{subsec:numerics-force-variance}.

\subsection{Convergence and computational complexity}
\label{subsec:convergence}

We now study the convergence of RBEP-based MD simulations. Consider the underdamped Langevin dynamics
\begin{equation}
 d\bm r_i=\bm v_i\,dt,
 \label{eq:langevin-r}
\end{equation}
\begin{equation}
 m_i\,d\bm v_i
 =\left[\bm F_i-\gamma\bm v_i\right]dt
 +\sqrt{\frac{2\gamma}{\beta}}\,d\bm W_i,
 \label{eq:langevin-v}
\end{equation}
where $\bm W_i$ are independent Wiener processes, $\gamma$ is the friction coefficient, $\beta=1/(k_{\text{B}}T)$ is the reciprocal of thermal energy with $k_{\text{B}}$ the Boltzmann constant, and $(\bm r_i,\bm v_i)$ denote the solution driven by the deterministic force $\bm F_i=\bm F_{\Nker,i}+\bm F_{\Fker,i}^{c}$ with the truncated Fourier sum. Let $(\widetilde{\bm r}_i,\widetilde{\bm v}_i)$ denote the solution with $\bm F_i$ replaced by the RBEP force $\widetilde{\bm F}_{i}=\bm{F}_{i}+\bm\Xi_{i}$. We couple the two trajectories using the same initial data and Wiener processes, as in finite-time analyses of random-batch dynamics~\cite{jin2020rbm,jin2022secondorder,jin2021rbe,liang2023rbsog}.
At each time step of size $\Delta t$, a new MH batch is drawn
independently of the previous ones.

\begin{theorem}[MD convergence]\label{thm:timeconvergence}
Suppose the force field is bounded and Lipschitz and the random batch approximation satisfies
\begin{equation}
 \E\bm\Xi_i=\bm 0,
 \qquad
 \E|\bm\Xi_i|^2\le\Lambda.
\end{equation}
Under synchronous coupling of the initial data and Wiener processes, for any finite $T>0$ there exists $C(T)>0$ such that
\begin{equation}
 \max_{t\in[0,T]}
 \left[
 \frac1N\sum_{i=1}^{N}
 \E\left(
 |\bm r_i(t)-\widetilde{\bm r}_i(t)|^2
 +|\bm v_i(t)-\widetilde{\bm v}_i(t)|^2
 \right)
 \right]^{1/2}
 \le C(T)\sqrt{\Lambda\Delta t}.
 \label{eq:trajectory-bound}
\end{equation}
\end{theorem}
The proof follows the arguments of Refs.~\cite{jin2020rbm,jin2021rbe}
and is omitted.

Combining Theorem~\ref{thm:timeconvergence} with the $O(P^{-1})$ variance estimate in Theorem~\ref{thm:variance} gives a trajectory error of $O(\sqrt{\Delta t/P})$. For regular forces, error estimates that are uniform in time can be established as in Ref.~\cite{jin2022secondorder}. The Coulomb kernel is singular at the origin and does not satisfy the bounded Lipschitz condition. In all-atom MD simulations, however, strong short-range repulsion prevents particles from overlapping, and we expect the bound in Eq.~\eqref{eq:trajectory-bound} to remain valid. A rigorous convergence proof for singular forces is left for future work.

The random batch approximation introduces additional force fluctuations, which can cause artificial heating. Under Euler--Maruyama time stepping with independent batches, the heating rate is $O(\Lambda\Delta t)$. In NVT simulations, this heating can be controlled by Langevin~\cite{leimkuhler2015molecular,leroy2024adaptive} or Nos\'e--Hoover (NH) thermostats~\cite{nose1984unified,martyna1992nose}. For the Langevin thermostat, the resulting temperature shift can be compensated by subtracting the estimated batch variance from the thermostat noise~\cite{xu2024variance}. The NH thermostat adjusts its friction through kinetic-energy feedback and dissipates the excess heat without prior knowledge of the force variance~\cite{jones2011adaptive}. We expect a bound similar to Eq.~\eqref{eq:trajectory-bound} to hold for the NH thermostat, although its proof remains open. For extensions of random batch MD to the NVE and NPT ensembles, see Refs.~\cite{liang2024energystable,liang2022rbenpt,jiang2026random}.

Finally, we analyze the computational complexity of the RBEP method. For fixed density and cutoff $r_c$, each particle has $O(1)$ near-field neighbors, so the short-range cost is $O(N)$. The Fourier component requires the computation of $P$ sampled structure factors $\{\rho(\bm k_\ell)\}_{\ell=1}^{P}$, where each structure factor has $O(N)$ cost and is reused for all particles. Hence the long-range cost is $O(PN)$. In a distributed-memory implementation, each process computes local contributions to the $P$ structure factors, followed by a global reduction of $O(P)$ complex numbers, whose size does not depend on $N$. For fixed $P$ and $r_c$, the RBEP method therefore has $O(N)$ complexity per time step.

\section{Numerical experiments}
\label{sec:numerics}

We examine the stochastic-force variance and its dependence on system
size, assess MD observables in bulk water and concentrated LiTFSI,
and evaluate the computational cost and parallel scalability of RBEP.
RBEP is compared with RBE and RBSOG, with PPPM serving as the
deterministic reference where appropriate. Unless otherwise stated,
the real-space cutoff is $r_c=10\,\text{\AA}$, and RBEP uses
$a=9.5392$, corresponding to a splitting tolerance of $\varepsilon=10^{-3}$.
RBE uses the real-space screening function
$\operatorname{erfc}(\sqrt{\alpha}\,r)$ with
$\alpha\simeq0.07120\,\text{\AA}^{-2}$, and RBSOG uses
$b\simeq1.63$ and $\sigma\simeq3.63\,\text{\AA}$~\cite{liang2023rbsog}
with 16 Gaussian terms and analytically determined coefficients.
The high-accuracy reference uses tolerances of $10^{-10}$ for the net-force test, $10^{-8}$ for bulk water, and $10^{-6}$ for LiTFSI. For the stochastic methods, we examine the force variance separately from the kernel-decomposition error and assess MD accuracy through the sampled physical observables.

\subsection{Stochastic-force variance and system-size dependence}
\label{subsec:numerics-force-variance}

\begin{figure}[!htbp]
\centering
\includegraphics[width=0.92\linewidth]{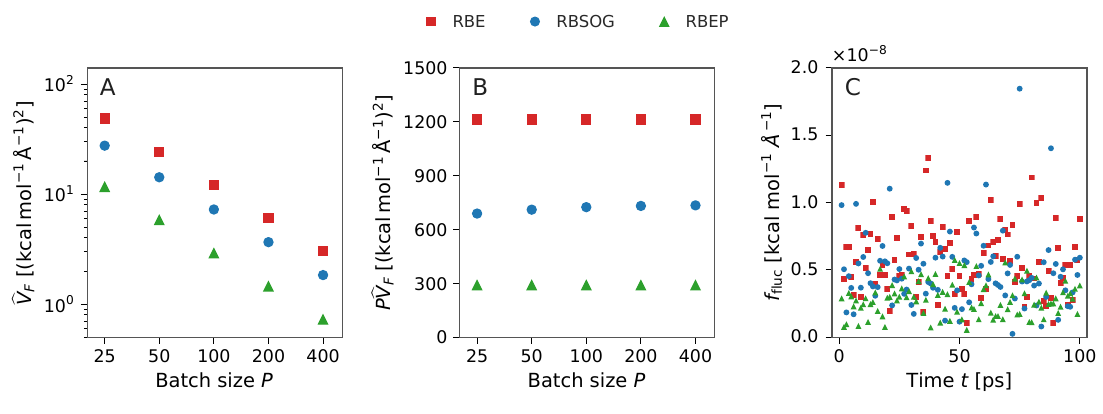}
\caption{Stochastic-force statistics for 21,624 SPC/E water atoms.
Panels (A) and (B) show the per-atom force variance $\widehat V_F$
and $P\widehat V_F$, respectively, averaged over 1000 batches on each
of 100 configurations. Panel (C) shows the net-force
fluctuations~\eqref{eq:rbep_net_force_residual} at $P=100$.}
\label{fig:rbep-force-P}
\end{figure}

We consider 100 configurations of SPC/E water~\cite{berendsen1987spce} (21,624 atoms) sampled
at intervals of $1\,\mathrm{ps}$. For each configuration and batch size, we evaluate $1000$ times on the same
coordinates for each method. The configuration-averaged force
variance per atom is
\begin{equation}\label{eq:rbep_sample_centered_variance}
\widehat V_F
=\left\langle
\frac{1}{N}\sum_{i=1}^{N}\sum_{\nu\in\{x,y,z\}}
\widehat{\operatorname{Var}}_{\mathrm{batch}}
\!\left[\widetilde F_{i,\nu}\right]
\right\rangle_{\mathrm{conf}}.
\end{equation}
Because the variance is computed over batches at fixed coordinates, it
isolates the stochastic fluctuations from the deterministic force bias. The measured force variance follows the predicted $P^{-1}$ scaling
for all three methods, and $P\widehat V_F$ remains nearly constant (Fig.~\ref{fig:rbep-force-P}(A)--(B)). For RBEP, this agrees with Theorem~\ref{thm:mh-correlation}, since the correlation factor $\kappa_D$ is independent of $P$. At a fixed batch size, the variance of RBEP is approximately one quarter that of RBE, with RBSOG in between. RBEP can therefore reach a comparable variance level with fewer sampled
modes. At $P=100$, we also examine the net-force fluctuation
\begin{equation}\label{eq:rbep_net_force_residual}
f_{\mathrm{fluc}}(t)
=\frac{1}{N}\left|
\sum_{i=1}^{N}\left[
\widetilde{\mathbf F}_i(t)-\mathbf F_i^{\mathrm{PPPM}}(t)
\right]\right|.
\end{equation}
On identical coordinates, the residuals are of order $10^{-8}$
kcal mol$^{-1}$ \AA$^{-1}$ or smaller (Fig.~\ref{fig:rbep-force-P}(C)),
consistent with net-force cancellation to numerical precision.

\begin{figure}[!htbp]
\centering
\includegraphics[width=0.90\linewidth]{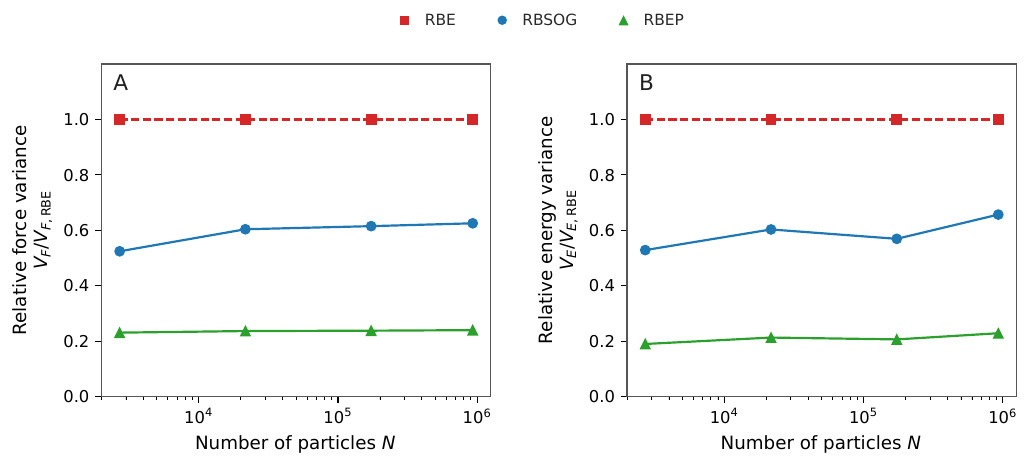}
\caption{System-size dependence of the estimator variance at fixed
density and $P=100$. Panels (A) and (B) show the per-atom force
variance and the variance of the native sampled potential-energy
estimator per atom, respectively, normalized by the corresponding
RBE values at each $N$. Each value averages $1000$ evaluations on three configurations.}
\label{fig:rbep-size}
\end{figure}

We next fix $P=100$ and vary the system size at fixed density over
$N=2703$, $21624$, $172992$, and $927129$ atoms, corresponding to cubic
boxes with side lengths $3$, $6$, $12$, and $21\,\mathrm{nm}$. The
systems are generated by integer replication of a 2703-atom cell and
equilibrated with PPPM at $298\,\mathrm K$, and the variance for each
size is estimated from 1000 batches on each of three configurations
sampled at $20$, $25$, and $30\,\mathrm{ps}$. At all four system sizes,
RBEP yields the lowest variances for both the force and potential-energy
estimators (Fig.~\ref{fig:rbep-size}). For the largest system
($927{,}129$ atoms), the per-atom force variance of RBEP is about
$24\%$ of the corresponding RBE value at $P=100$. At $N=2703$, the
measured variance ratios of $4.34$ (RBE) and $2.27$ (RBSOG) relative to
RBEP agree with the values of $4.27$ and $2.26$ predicted by
Eq.~\eqref{eq:configuration-variance}. Since the variance scales as $P^{-1}$, batch sizes in the ratio $1:2:4$
for RBEP, RBSOG, and RBE give roughly comparable force variances. We use this
ratio in the MD comparisons below to examine whether comparable force
variances lead to comparable accuracy in the MD observables.

\subsection{Bulk-water structure and dynamics}
\label{subsec:numerics-water}

\begin{figure}[!htbp]
\centering
\includegraphics[width=0.92\linewidth]{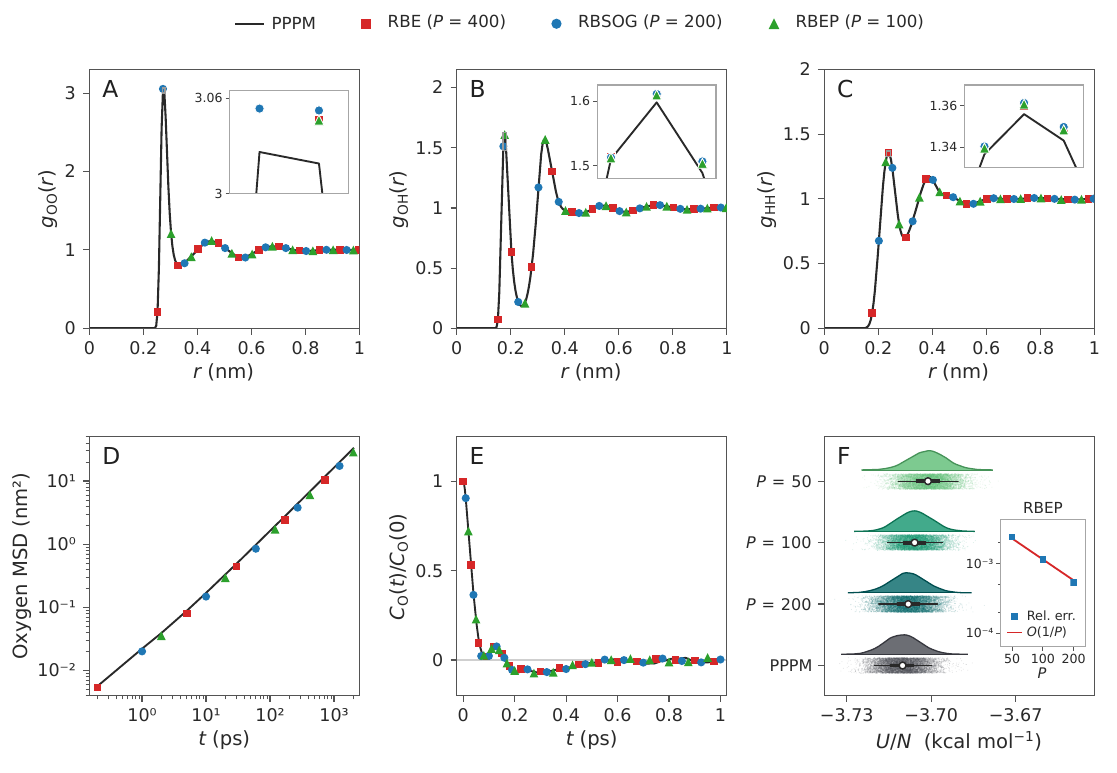}
\caption{Structural, dynamical, and energetic observables for bulk
SPC/E water. Panels (A)--(E) use $2\,\mathrm{ns}$ trajectories:
(A)--(C) O--O, O--H, and H--H RDFs, with first-peak insets;
(D) oxygen MSD with center-of-mass motion removed; and
(E) normalized oxygen VACF. The batch sizes are $P=100$, $200$,
and $400$ for RBEP, RBSOG, and RBE, respectively.
Panel (F) shows the potential energy per atom, $U/N$, reported by
RBEP ($P=50$, $100$, $200$) and PPPM (tolerance $10^{-4}$).
White dots mark the means. Thick and thin bars span the 25th--75th
and 5th--95th percentiles, respectively. The inset shows the absolute
relative errors of the RBEP means. The red line is an $O(1/P)$ guide.}
\label{fig:rbep-water}
\end{figure}

Next we test the accuracy of RBEP on practical MD simulations. We simulate 7208 SPC/E water molecules (21,624 atoms) in a cubic box of side length $6\,\mathrm{nm}$ at $298\,\mathrm K$, using a
$1\,\mathrm{nm}$ cutoff, a $1\,\mathrm{fs}$ time step, SHAKE constraints on the water bonds and angles, and a Nos\'e--Hoover thermostat with a damping time of $100\,\mathrm{fs}$. Each run consists of $200\,\mathrm{ps}$ of equilibration followed by
$2\,\mathrm{ns}$ of NVT production, from which the radial distribution functions (RDFs), mean-squared displacements (MSDs), and velocity autocorrelation functions (VACFs) are computed. The batch sizes are $P=100$, $200$, and $400$ for RBEP, RBSOG, and RBE, respectively. All three stochastic methods reproduce the main RDF peak positions and shell structure of the PPPM reference, with some differences in the first-peak heights (Fig.~\ref{fig:rbep-water}(A)--(C)). The oxygen MSDs show a similar time dependence, although the differences become more visible at longer lag times, and the normalized VACFs capture the initial decay and the negative correlation of the reference (Fig.~\ref{fig:rbep-water}(D)--(E)). With half the batch size of RBSOG and one quarter that of RBE, RBEP thus reproduces the same main structural and dynamical features, consistent with the comparable force variances of the three methods.

We also compare the distributions of the potential energy, which test how
accurately RBEP samples the canonical ensemble. Each method is run from the
same four initial configurations with a time step of $0.5\,\mathrm{fs}$ and
a Langevin thermostat ($100\,\mathrm{fs}$ damping time). After
$100\,\mathrm{ps}$ of equilibration, each run is sampled every
$0.2\,\mathrm{ps}$ for $400\,\mathrm{ps}$. The reference mean energy is
obtained by reevaluating the PPPM frames at a tolerance of $10^{-8}$. As
shown in Fig.~\ref{fig:rbep-water}(F), the RBEP and PPPM distributions have
nearly the same shape and width. The RBEP means are slightly higher than the
reference, with relative errors of $0.24\%$, $0.12\%$, and $0.05\%$ for
$P=50$, $100$, and $200$, respectively. The error decays as $O(P^{-1})$,
consistent with the artificial heating of random batch dynamics, which is
proportional to the force variance (Section~\ref{subsec:convergence}).

\FloatBarrier
\subsection{Concentrated LiTFSI electrolyte}
\label{subsec:numerics-litfsi}

To test RBEP in a system containing both ions and neutral molecules,
we consider an aqueous LiTFSI solution at a molality of
$5\,\mathrm{mol\,kg^{-1}}$, with 1000 water molecules and 90 LiTFSI
ion pairs (4440 atoms) in a periodic cube of side length
$3.675\,\mathrm{nm}$. All methods use the force-field parameters from
the LiTFSI simulations in Ref.~\cite{liang2023rbsog}, which are based
on the force field of Ref.~\cite{canongia2004litfsi} for TFSI, with
net charges of $+0.8e$ and $-0.8e$ on Li and TFSI and site charges of
$-1.0484e$ and $+0.5242e$ on water oxygen and hydrogen, respectively.
RBEP, RBSOG, and RBE use the same batch sizes as in the bulk-water
comparison ($P=100$, $200$, and $400$), and all four methods,
including PPPM, start from the same coordinates and velocities. The
simulations use a time step of $0.5\,\mathrm{fs}$, a $1\,\mathrm{nm}$
cutoff, SHAKE constraints on water, and a Nos\'e--Hoover thermostat at
$298\,\mathrm{K}$ with a damping time of $5\,\mathrm{fs}$. For each
method, $20\,\mathrm{ps}$ of NVT equilibration is followed by a
$2\,\mathrm{ns}$ production run without restarting the thermostat, and
RDFs are sampled every $0.1\,\mathrm{ps}$.

\begin{figure}[!htbp]
\centering
\includegraphics[width=0.94\linewidth]{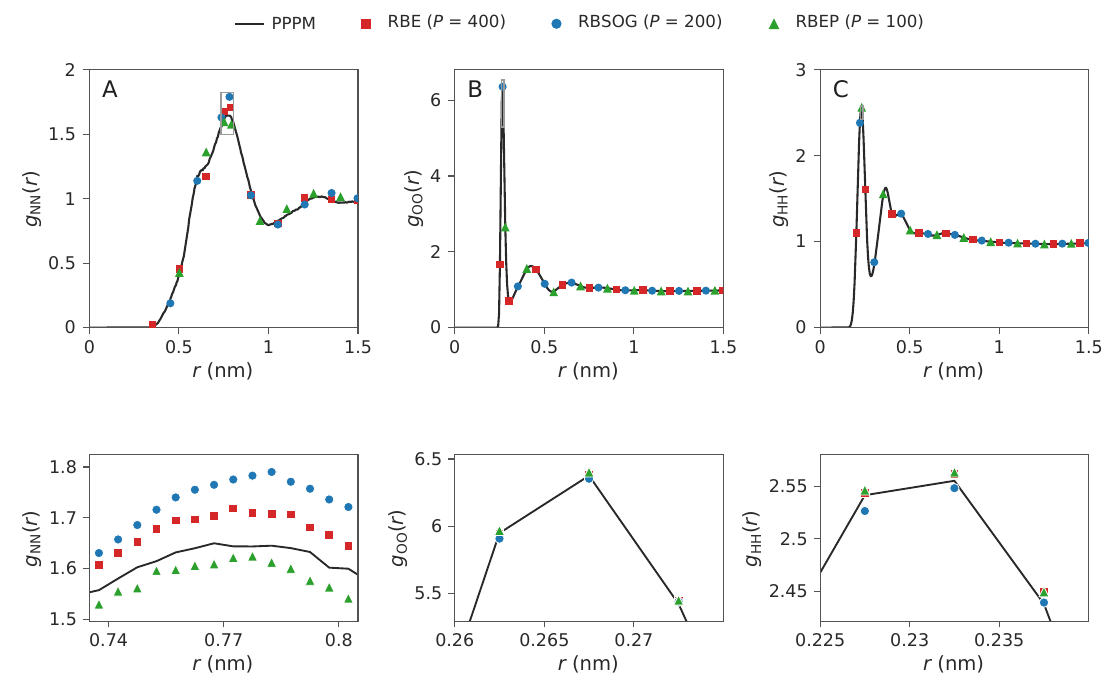}
\caption{RDFs for $5\,\mathrm{mol\,kg^{-1}}$ aqueous LiTFSI.
Panels (A)--(C) show TFSI N--N, water O--O, and water H--H RDFs,
respectively, from $2\,\mathrm{ns}$ MD trajectories. The lower panels enlarge the first peaks. Solid lines denote PPPM, and symbols denote RBE ($P=400$), RBSOG ($P=200$), and RBEP ($P=100$).}
\label{fig:rbep-litfsi}
\end{figure}

MD results on this system are shown in Fig.~\ref{fig:rbep-litfsi}. The TFSI N--N RDF probes anion--anion correlations, whereas the water O--O and H--H RDFs characterize the solvent structure. RBEP reproduces the main peak and the surrounding shells of the PPPM N--N RDF, and its first-peak height is closer to the reference than those of RBE and RBSOG (Fig.~\ref{fig:rbep-litfsi}(A)). The water RDFs show similar peak positions and overall profiles for all methods (Fig.~\ref{fig:rbep-litfsi}(B)--(C)). The variance reduction of RBEP thus permits a smaller batch size while retaining the main structural features of the concentrated electrolyte.

\subsection{System-size scaling and weak scalability}
\label{subsec:numerics-weak-scaling}

\begin{figure}[!htbp]
\centering
\includegraphics[width=0.80\linewidth]{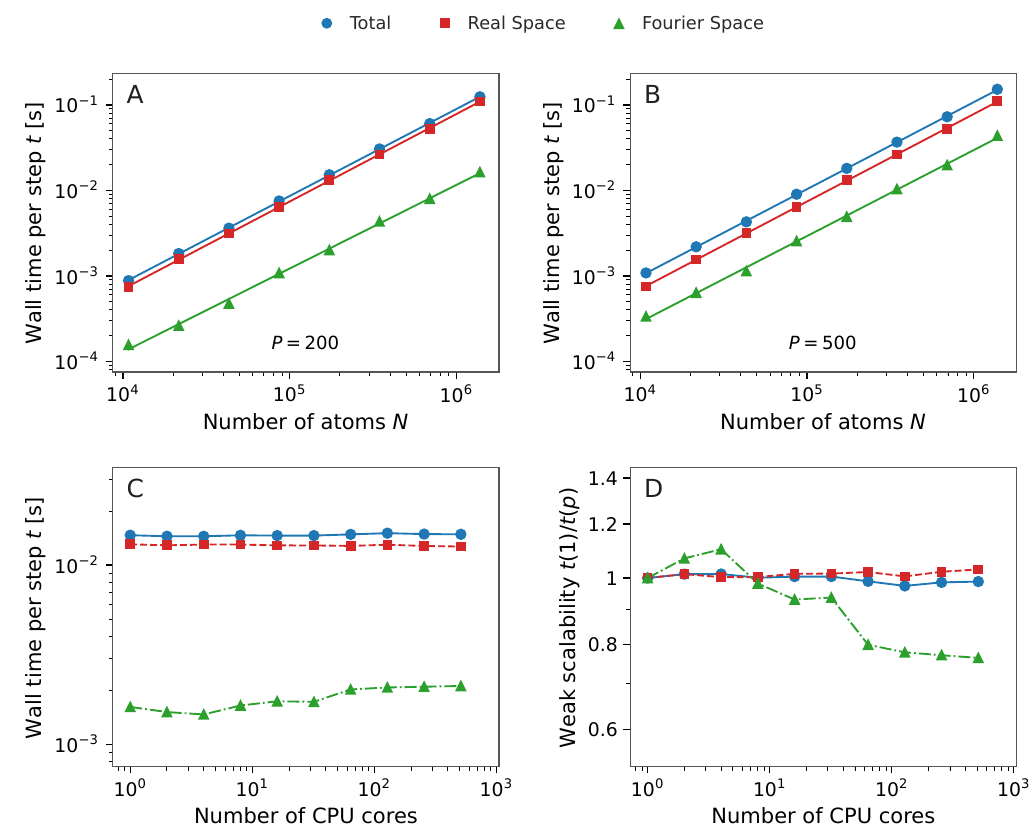}
\caption{Time per step and weak scaling of RBEP.
(A,B) Timings on a single 64-core node at $P=200$ and $P=500$, respectively. Solid lines are independent log--log fits over all eight system sizes.
(C,D) Time per step and weak scaling efficiency $t(1)/t(p)$ at $P=200$, with 2,703 atoms per core.
Total is the sum of the real-space and Fourier-space timings for each step. Each point is the median of three independent runs.}
\label{fig:rbep-size-weak}
\end{figure}

The performance tests are run on the Siyuan Mark-I cluster at Shanghai
Jiao Tong University, whose nodes each have two 32-core Intel Xeon
Platinum 8358 processors at $2.60\,\mathrm{GHz}$. We use one MPI rank per physical core and one OpenMP thread per rank. To examine how the cost depends on system size, we increase the particle count from $10,812$ to $1,383,936$ atoms on a single $64$-core node with $P=200$ and $P=500$, using integer replicas of the same initial water configuration. Each run contributes $1000$ paired near- and far-field timings, and we report the real- and Fourier-space times together with their sum (Total). At both batch sizes, the real- and Fourier-space times grow nearly linearly with the number of atoms
(Fig.~\ref{fig:rbep-size-weak}(A)--(B)). The real-space calculation
accounts for most of the force-evaluation time, and increasing the
batch size from 200 to 500 raises the Fourier-space cost while leaving the real-space time nearly unchanged. For weak scaling, we increase the system size and the core count together, keeping 2,703 atoms per core. Ideally, the time per step is then independent of the core count, so that $t(1)/t(p)=1$. The real-space time remains nearly constant, whereas the Fourier-space time increases at higher core counts (Fig.~\ref{fig:rbep-size-weak}(C)). Because the Fourier-space calculation accounts for only a small fraction of the force-evaluation time, the combined time varies only from $1.45\times10^{-2}$ to $1.51\times10^{-2}\,\mathrm{s}$ per step over 1--512 cores, and the weak-scaling efficiency stays close to unity (Fig.~\ref{fig:rbep-size-weak}(D)).

\subsection{Strong scaling}
\label{subsec:numerics-scaling}

We now test strong scaling, in which the system size is fixed while the
number of cores $p$ increases. Ideally, the time per step $t(p)$ decreases
as $1/p$, so that the strong-scaling efficiency $t(1)/(p\,t(p))$ equals one.
We first compare RBEP with PPPM for 72,981 SPC/E water atoms in a $9\,\mathrm{nm}$ cubic box using up to $2048$ cores. RBEP uses $P=200$
and PPPM uses the Ewald parameter
$\sqrt{\alpha}=0.26683\,\text{\AA}^{-1}$ and a $10\,\text{\AA}$ cutoff
with fifth-order interpolation and an automatically selected $48^3$
mesh at tolerance $10^{-4}$. Each run consists of 2000 steps with a
time step of $0.5\,\mathrm{fs}$, a thermostat temperature of
$298\,\mathrm{K}$, and a damping time of $5\,\mathrm{fs}$. We time
the near and far fields over 1000 force evaluations.

\begin{figure}[!htbp]
\centering
\includegraphics[width=0.92\linewidth,trim=0 15bp 0 0,clip]{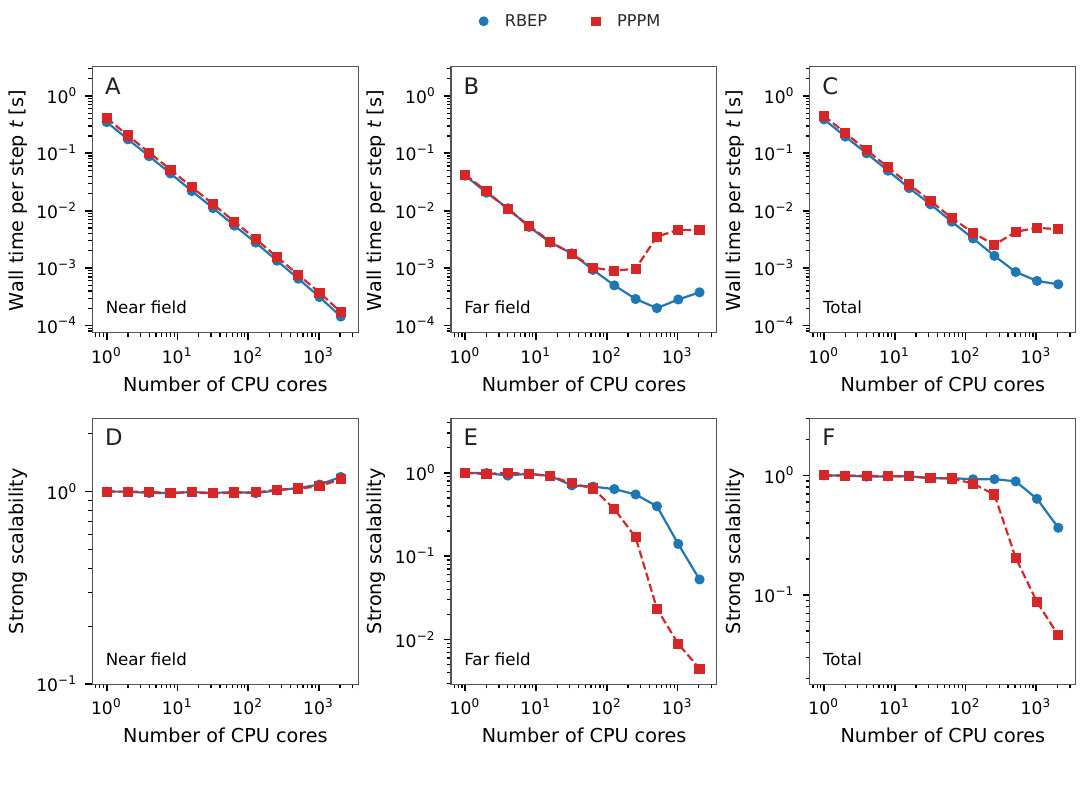}
\caption{Strong scaling of PPPM and RBEP ($P=200$) for 72,981 SPC/E
water atoms. Panels (A)--(C) show the near-field, far-field, and
total wall times per step, respectively, where Total is the sum of the
near- and far-field times; panels (D)--(F) show the corresponding
strong-scaling efficiencies.
Each near- and far-field point is the median of three timing runs, and
each efficiency is normalized by the one-core value for the same
method and timing interval.}
\label{fig:rbep-strong-scaling}
\end{figure}

For both methods, the near-field time scales approximately as $1/p$ (Fig.~\ref{fig:rbep-strong-scaling}(A) and (D)).
The methods differ in the far field, where the minimum time occurs
at 128 cores for PPPM and 512 cores for RBEP
(Fig.~\ref{fig:rbep-strong-scaling}(B) and (E)). This is because the distributed FFTs
in PPPM require repeated global data redistributions, whereas RBEP uses only one global
reduction of the $P$ structure factors.
On 2048 cores, RBEP reduces the far-field time per step from
$4.60\times10^{-3}\,\mathrm{s}$ for PPPM to
$3.79\times10^{-4}\,\mathrm{s}$, a factor of $12.1$, while the near-field times are comparable. The total
force-evaluation time therefore decreases from $4.77\times10^{-3}$
to $5.22\times10^{-4}\,\mathrm{s}$ per step, giving a speedup of
$9.1$ (Fig.~\ref{fig:rbep-strong-scaling}(C) and (F)).

\begin{table}[!htbp]
\centering
\caption{Time per step for 1,383,936 SPC/E water atoms in a $24\,\mathrm{nm}$
cubic box. Both sets of timings come from the same runs of RBE
($P=400$), RBSOG ($P=200$), and RBEP ($P=100$).
The nonbonded force evaluation time is the sum of the LAMMPS
\texttt{Pair} and \texttt{Kspace} timings, including both
Lennard--Jones and Coulomb interactions.}
\label{tab:rbep-scaling-cost}
\small
\newcommand{\steptime}[2]{\ensuremath{#1\times10^{#2}}}
\setlength{\tabcolsep}{2pt}
\renewcommand{\arraystretch}{1.08}
\begin{tabular*}{\linewidth}{@{\extracolsep{\fill}}rcccccc@{}}
\toprule
& \multicolumn{3}{c}{Nonbonded force evaluation (s)}
& \multicolumn{3}{c}{Complete MD step (s)} \\
\cmidrule(lr){2-4}\cmidrule(l){5-7}
Cores & RBE & RBSOG & RBEP & RBE & RBSOG & RBEP \\
\midrule
1 & \steptime{8.22}{0} & \steptime{5.57}{0} & \steptime{4.26}{0} & \steptime{8.88}{0} & \steptime{6.23}{0} & \steptime{4.99}{0} \\
4 & \steptime{2.12}{0} & \steptime{1.46}{0} & \steptime{1.12}{0} & \steptime{2.31}{0} & \steptime{1.64}{0} & \steptime{1.32}{0} \\
16 & \steptime{5.46}{-1} & \steptime{3.83}{-1} & \steptime{2.88}{-1} & \steptime{6.05}{-1} & \steptime{4.35}{-1} & \steptime{3.45}{-1} \\
64 & \steptime{1.49}{-1} & \steptime{1.12}{-1} & \steptime{8.32}{-2} & \steptime{1.72}{-1} & \steptime{1.28}{-1} & \steptime{1.02}{-1} \\
256 & \steptime{3.72}{-2} & \steptime{2.83}{-2} & \steptime{2.06}{-2} & \steptime{4.31}{-2} & \steptime{3.35}{-2} & \steptime{2.66}{-2} \\
1024 & \steptime{1.09}{-2} & \steptime{9.19}{-3} & \steptime{5.43}{-3} & \steptime{1.35}{-2} & \steptime{1.13}{-2} & \steptime{8.21}{-3} \\
\bottomrule
\end{tabular*}
\end{table}

We next examine how much of the time saved in force evaluation
carries over to a complete MD step. Table~\ref{tab:rbep-scaling-cost}
compares the cost of RBE ($P=400$), RBSOG ($P=200$), and RBEP ($P=100$)
for 1,383,936 SPC/E water atoms, with batch sizes motivated by the
force variances measured in Section~\ref{subsec:numerics-force-variance}.
The left columns report the nonbonded force evaluation time, and the
right columns report the median wall time of a complete MD step, which
also includes time integration, neighbor-list updates, and the
communication of atom data between ranks. RBEP is the fastest by both
measures at all six core counts. On 1024 cores, its nonbonded force
evaluation takes $5.43\times10^{-3}\,\mathrm{s}$ per step, a speedup of
$2.01$ over RBE and $1.69$ over RBSOG. The remaining work takes
$2.78\times10^{-3}\,\mathrm{s}$, or $34\%$ of the RBEP step time,
compared with $19\%$ for both RBE and RBSOG. A complete RBEP step takes
$8.21\times10^{-3}\,\mathrm{s}$, so the speedups for a complete step
are $1.64$ and $1.38$, respectively. Even so, most of the absolute time
savings are retained.

\FloatBarrier

\section{Concluding remarks}
\label{sec:conclusion}

In this work, we have developed the RBEP method for MD simulations of
charged systems. The PSWF-based decomposition separates the Coulomb kernel
into a compactly supported short-range part and a long-range part with a
concentrated Fourier spectrum. The latter is evaluated through random batch
importance sampling, avoiding communication-intensive FFTs while retaining
linear complexity. The sampling law captures the leading radial dependence
of the low-frequency Fourier force in a charge-neutral system. We prove
that the force estimator is unbiased, derive bounds on its variance, and
analyze the convergence of RBEP-based MD. We also propose a formula that
predicts the force variance from the kernel spectrum and the charge
fluctuations, and its predictions agree with the measured variance ratios.

Numerical results show that RBEP reduces the stochastic-force variance by
approximately a factor of four relative to RBE at the same batch size.
RBEP captures the main structural and dynamical properties of bulk water
and the main structural properties of concentrated LiTFSI using smaller
batches than RBE and RBSOG. In the strong-scaling test with 72,981 atoms on
2048 CPU cores, RBEP reduces the far-field time to about $1/12$ of that of
PPPM and the total force-evaluation time by nearly an order of magnitude. For 1,383,936 atoms
on 1024 cores, RBEP speeds up a complete MD step by factors of $1.64$ over
RBE and $1.38$ over RBSOG. The force-evaluation time grows nearly linearly
with system size and shows good scalability for systems exceeding one
million atoms.

The RBEP framework can be extended to general inverse-power-law kernels
by combining the decompositions developed in
Refs.~\cite{liang2026prolate,jiang2025dual} with suitable importance
sampling strategies. Future work will explore adaptive kernel
decompositions and direction-dependent importance sampling for strongly
inhomogeneous and anisotropic systems, extensions to partially periodic
systems~\cite{gan2025fast,liang2020harmonic}, and GPU
implementations~\cite{gao2026,zhou2026rbmd}.

\paragraph{Code and data availability.}
The LAMMPS implementation of RBEP, together with the input files, is
publicly available at \url{https://github.com/junyulin2004/RBEP}.

\appendix
\section{Derivation of the PSWF Fourier-force truncation estimate}
\label{app:truncation}

We derive Eq.~\eqref{eq:truncation-discrete}
by averaging the squared Fourier truncation error
over independent particle positions uniformly
distributed in the periodic cell. For a nonzero
Fourier mode, the self term in
$\operatorname{Im}[e^{-i\bm k\cdot\bm r_i}\rho(\bm k)]$
vanishes. Independence removes cross terms
between distinct source particles, while
Fourier orthogonality gives
\begin{equation}
 \left\langle
 \sin\!\left(\bm k\cdot(\bm r_j-\bm r_i)\right)
 \sin\!\left(\bm k'\cdot(\bm r_j-\bm r_i)\right)
 \right\rangle
 =\frac12
 \left(\mathbf 1_{\bm k'=\bm k}
       -\mathbf 1_{\bm k'=-\bm k}\right).
 \label{eq:truncation-orthogonality}
\end{equation}
The two contributions with $\bm k'=\pm\bm k$
are equal after including the sign of the Fourier
force factor. Their sum gives
Eq.~\eqref{eq:truncation-discrete}.
Replacing the lattice sum by a radial integral yields
\begin{equation}
 \delta_{c,i}^2
 \approx
 \frac{q_i^2\sum_{j\ne i}q_j^2}{2\pi^2V}
 \int_{K_c}^{\infty}
 k^4\left|\widehat{\Fker}(k)\right|^2\,dk.
 \label{eq:truncation-continuum}
\end{equation}
The measure contributes $k^2\,dk$, and taking
the force adds another $k^2$ to the squared
Fourier multiplier. Extend $\psi_0^a$ by zero
outside $[-1,1]$ and define its one-dimensional
Fourier transform by
\begin{equation}
 \widehat{\psi}_0^a(\omega)
 :=\int_{-1}^{1}\psi_0^a(t)e^{-i\omega t}\,dt.
 \label{eq:pswf-window-transform}
\end{equation}
The finite Fourier eigenfunction relation~\cite{slepian1965some} gives
$\widehat{\psi}_0^a(\omega)
=\lambda_0\psi_0^a(\omega/a)$ for $|\omega|\le a$.
Thus the fraction of Fourier energy inside this band is
$\mu_0(a)=a\lambda_0^2/(2\pi)$. By Parseval's identity,
\begin{equation}
 \int_a^\infty
 \left|\widehat{\psi_0^a}(\omega)\right|^2\,d\omega
 =2\pi\bigl(1-\mu_0(a)\bigr)
  \int_0^1|\psi_0^a(t)|^2\,dt.
 \label{eq:pswf-tail-parseval}
\end{equation}
Since $K_c=a/r_c$, the force-weighted tail integral is
\begin{equation}
 \begin{aligned}
 \int_{K_c}^\infty
 k^4\left|\widehat{\Fker}(k)\right|^2\,dk
 &=\frac{4\pi^2}{C_0^2r_c}
   \int_a^\infty
   \left|\widehat{\psi_0^a}(\omega)\right|^2\,d\omega\\
 &=\frac{8\pi^3}{C_0^2r_c}
   \bigl(1-\mu_0(a)\bigr)
   \int_0^1|\psi_0^a(t)|^2\,dt.
 \end{aligned}
 \label{eq:pswf-force-tail}
\end{equation}
Substitution into Eq.~\eqref{eq:truncation-continuum} yields
the first line of Eq.~\eqref{eq:truncation-pswf}. To make the decay with $a$ explicit, use the classical
concentration-eigenvalue asymptotic~\cite{slepian1965some},
\begin{equation}
 1-\mu_0(a)
 =4\sqrt{\pi a}\,e^{-2a}\bigl[1+O(a^{-1})\bigr],
 \qquad a\to\infty.
 \label{eq:pswf-leakage-asymptotic}
\end{equation}
For $t=O(a^{-1/2})$, the first PSWF has
the leading Gaussian profile
$\psi_0^a(0)e^{-at^2/2}$, which gives
\[
 \begin{aligned}
 C_0
 \sim\psi_0^a(0)\sqrt{\frac{\pi}{2a}},\qquad
 \int_0^1|\psi_0^a(t)|^2\,dt
 \sim|\psi_0^a(0)|^2\frac{\sqrt{\pi}}{2\sqrt{a}}.
 \end{aligned}
\]
Thus the normalization-independent ratio satisfies
\[
 \frac{\int_0^1|\psi_0^a(t)|^2\,dt}{C_0^2}
 \sim\sqrt{\frac{a}{\pi}}.
\]
Together with
Eq.~\eqref{eq:pswf-leakage-asymptotic}, this gives
\begin{equation}
 \frac{1-\mu_0(a)}{C_0^2}
 \int_0^1|\psi_0^a(t)|^2\,dt
 =4a e^{-2a}\bigl[1+o(1)\bigr],
 \qquad a\to\infty,
 \label{eq:pswf-normalized-tail-asymptotic}
\end{equation}
giving the second line of
Eq.~\eqref{eq:truncation-pswf}. For fixed $r_c$
and bounded $V^{-1}\sum_{j\ne i}q_j^2$,
the continuum RMS estimate decays as
$O(\sqrt{a}\,e^{-a})$. This leads to the
selection rule $a=O(\log\varepsilon^{-1})$
for a prescribed relative tolerance with
the other scales fixed.

\section{Continuum variance coefficients}
\label{app:continuum}

We compare the continuum variance coefficients
$\Gamma[\Fker]$ for PSWF, Gaussian Ewald,
and SOG splittings~\cite{ewald1921,jin2021rbe,predescu2020useries,liang2023rbsog}.
For all three kernels, the sampling weight is
$k^2\widehat{\Fker}(k)$. Applying
Eq.~\eqref{eq:sum-integral} and integrating
over radial wave number gives
\begin{equation}
 \Gamma[\Fker]
 \approx\frac1{4\pi^4}
 \left(\int_0^{K_{\max}}k^4\widehat{\Fker}(k)\,dk\right)
 \left(\int_0^{K_{\max}}k^2\widehat{\Fker}(k)\,dk\right).
 \label{eq:radial-density}
\end{equation}
Here $K_{\max}$ denotes the Fourier cutoff. For PSWF, substituting
Eq.~\eqref{eq:pswf-fourier} and setting $t=kr_c/a$ gives
\begin{align*}
 \frac1V\sum_{\bm k\in\Kset_c}\widehat{\Fker}(k)
 &\approx\frac{\lambda_0}{\pi C_0}
 \int_0^{a/r_c}\psi_0^a(kr_c/a)\,dk
 =\frac{\lambda_0a}{\pi r_c},\\
 \frac1V\sum_{\bm k\in\Kset_c}k^2\widehat{\Fker}(k)
 &\approx\frac{\lambda_0}{\pi C_0}
 \int_0^{a/r_c}k^2\psi_0^a(kr_c/a)\,dk
 =\frac{\lambda_0a^3}{\pi C_0r_c^3}I_2(a).
\end{align*}
Multiplying these two expressions yields Eq.~\eqref{eq:pswf-GammaK}. The Gaussian Ewald and SOG Fourier kernels are
\cite{jin2021rbe,liang2023rbsog}
\begin{equation}
\begin{aligned}
 \widehat{\Fker}_{\mathrm E}(k)
 &=\frac{4\pi}{k^2}e^{-k^2/(4\alpha)},\\
 \widehat{\Fker}_{\mathrm{SOG}}(k)
 &=4\pi\sigma^2\log b
 \left[
 \theta e^{-\sigma^2k^2/2}
 +\sum_{m=1}^{\infty}b^{2m}e^{-\sigma^2b^{2m}k^2/2}
 \right].
\end{aligned}
\label{eq:sog-fhat}
\end{equation}
Here $\alpha>0$ is the Ewald splitting
parameter, $b>1$ is the SOG geometric
ratio, and $\sigma>0$ is the Gaussian width.
The factor $\theta$ controls the narrowest
Gaussian weight. For fixed $b$, the parameters
$\sigma$ and $\theta$ satisfy the matching
conditions $\Fker_{\mathrm{SOG}}(r_c)=1/r_c$ and
$\Fker_{\mathrm{SOG}}'(r_c)=-1/r_c^2$, with the smallest
positive root in $r_c/\sigma$ chosen as in
Ref.~\cite{predescu2020useries}.

For both the continuum coefficients and the discrete comparison
in Section~\ref{subsec:kernel-variance}, we use $r_c=10\,\text{\AA}$,
$a=9.5392$ for PSWF, $\alpha=0.0711997152\,\text{\AA}^{-2}$ for
Ewald, and $b=1.6297670883$, $\sigma=3.6337174090\,\text{\AA}$,
and $\theta=1.0078073530$ for SOG. We retain 16 Gaussian terms in the SOG kernel. For the continuum integrals,
$K_{\max}=a/r_c$ for PSWF and $K_{\max}=\infty$ for Ewald and SOG.
This gives
\begin{equation}
\bigl(\Gamma[\Fker_{\mathrm{PSWF}}],\,\Gamma[\Fker_{\mathrm E}],\,
\Gamma[\Fker_{\mathrm{SOG}}]\bigr)
\approx (5.3236,\,12.9091,\,8.8709)\times10^{-3}\,\text{\AA}^{-4}.
\label{eq:continuum-coefficients}
\end{equation}
The Ewald and SOG coefficients are approximately
$2.425$ and $1.666$ times the PSWF coefficient, respectively. These
ratios describe the kernel contribution to the variance bound.
Eq.~\eqref{eq:configuration-variance} uses the discrete sums
in Eq.~\eqref{eq:Gamma} for the specified periodic cell.

\begingroup
\small
\phantomsection

\endgroup

\addcontentsline{toc}{section}{References}
\begin{thebibliography}{10}

\bibitem{allen2017computer}
M.~P. Allen and D.~J. Tildesley, {\em Computer Simulation of Liquids}, Oxford University Press, 2nd~ed., 2017.

\bibitem{frenkel2023understanding}
D.~Frenkel and B.~Smit, {\em Understanding Molecular Simulation: From Algorithms to Applications}, Academic Press, 3rd~ed., 2023.

\bibitem{karplus2002molecular}
M.~Karplus and J.~A. McCammon, {\em Molecular dynamics simulations of biomolecules}, Nat. Struct. Biol., 9 (2002), pp.~646--652.

\bibitem{levin2002electrostatic}
Y.~Levin, {\em Electrostatic correlations: from plasma to biology}, Rep. Prog. Phys., 65 (2002), pp.~1577--1632.

\bibitem{honig1995classical}
B.~Honig and A.~Nicholls, {\em Classical electrostatics in biology and chemistry}, Science, 268 (1995), pp.~1144--1149.

\bibitem{sagui1999molecular}
C.~Sagui and T.~A. Darden, {\em Molecular dynamics simulations of biomolecules: {L}ong-range electrostatic effects}, Annu. Rev. Biophys. Biomol. Struct., 28 (1999), pp.~155--179.

\bibitem{ewald1921}
P.~P. Ewald, {\em {Die Berechnung optischer und elektrostatischer Gitterpotentiale}}, Ann. Phys., 369 (1921), pp.~253--287.

\bibitem{hu2014infinite}
Z.~Hu, {\em Infinite boundary terms of {E}wald sums and pairwise interactions for electrostatics in bulk and at interfaces}, J. Chem. Theory Comput., 10 (2014), pp.~5254--5264.

\bibitem{darden1993pme}
T.~Darden, D.~York, and L.~Pedersen, {\em Particle mesh {E}wald: {A}n {$N\cdot\log(N)$} method for {E}wald sums in large systems}, J. Chem. Phys., 98 (1993), pp.~10089--10092.

\bibitem{essmann1995spme}
U.~Essmann, L.~Perera, M.~L. Berkowitz, T.~Darden, H.~Lee, and L.~G. Pedersen, {\em A smooth particle mesh {E}wald method}, J. Chem. Phys., 103 (1995), pp.~8577--8593.

\bibitem{deserno1998mesh}
M.~Deserno and C.~Holm, {\em How to mesh up {E}wald sums. {II}. {A}n accurate error estimate for the particle-particle-particle-mesh algorithm}, J. Chem. Phys., 109 (1998), pp.~7694--7701.

\bibitem{lindbo2011spectral}
D.~Lindbo and A.-K. Tornberg, {\em Spectral accuracy in fast {E}wald-based methods for particle simulations}, J. Comput. Phys., 230 (2011), pp.~8744--8761.

\bibitem{barnes1986hierarchical}
J.~Barnes and P.~Hut, {\em A hierarchical {$O(N \log N)$} force-calculation algorithm}, Nature, 324 (1986), pp.~446--449.

\bibitem{greengard1987fast}
L.~Greengard and V.~Rokhlin, {\em A fast algorithm for particle simulations}, J. Comput. Phys., 73 (1987), pp.~325--348.

\bibitem{cheng1999fast}
H.~Cheng, L.~Greengard, and V.~Rokhlin, {\em A fast adaptive multipole algorithm in three dimensions}, J. Comput. Phys., 155 (1999), pp.~468--498.

\bibitem{carrier1988fast}
J.~Carrier, L.~Greengard, and V.~Rokhlin, {\em A fast adaptive multipole algorithm for particle simulations}, SIAM J. Sci. Statist. Comput., 9 (1988), pp.~669--686.

\bibitem{pouransari2015optimizing}
H.~Pouransari and E.~Darve, {\em Optimizing the adaptive fast multipole method for fractal sets}, SIAM J. Sci. Comput., 37 (2015), pp.~A1040--A1066.

\bibitem{thompson2022lammps}
A.~P. Thompson, H.~M. Aktulga, R.~Berger, D.~S. Bolintineanu, W.~M. Brown, P.~S. Crozier, P.~J. in't Veld, A.~Kohlmeyer, S.~G. Moore, T.~D. Nguyen, et~al., {\em {LAMMPS}---a flexible simulation tool for particle-based materials modeling at the atomic, meso, and continuum scales}, Comput. Phys. Commun., 271 (2022), p.~108171.

\bibitem{abraham2015gromacs}
M.~J. Abraham, T.~Murtola, R.~Schulz, S.~P{\'a}ll, J.~C. Smith, B.~Hess, and E.~Lindahl, {\em {GROMACS}: {H}igh performance molecular simulations through multi-level parallelism from laptops to supercomputers}, SoftwareX, 1--2 (2015), pp.~19--25.

\bibitem{arnold2013comparison}
A.~Arnold, F.~Fahrenberger, C.~Holm, O.~Lenz, M.~Bolten, H.~Dachsel, R.~Halver, I.~Kabadshow, F.~G{\"a}hler, F.~Heber, et~al., {\em Comparison of scalable fast methods for long-range interactions}, Phys. Rev. E, 88 (2013), p.~063308.

\bibitem{ayala2021scalability}
A.~Ayala, S.~Tomov, M.~Stoyanov, and J.~Dongarra, {\em Scalability issues in {FFT} computation}, in Parallel Computing Technologies (PaCT 2021), vol.~12942 of Lecture Notes in Comput. Sci., Cham, 2021, Springer, pp.~279--287.

\bibitem{jin2021rbe}
S.~Jin, L.~Li, Z.~Xu, and Y.~Zhao, {\em A random batch {E}wald method for particle systems with {C}oulomb interactions}, SIAM J. Sci. Comput., 43 (2021), pp.~B937--B960.

\bibitem{liang2022rbenpt}
J.~Liang, P.~Tan, L.~Hong, S.~Jin, Z.~Xu, and L.~Li, {\em A random batch {E}wald method for charged particles in the isothermal--isobaric ensemble}, J. Chem. Phys., 157 (2022), p.~144102.

\bibitem{liang2024energystable}
J.~Liang, Z.~Xu, and Y.~Zhao, {\em Energy stable scheme for random batch molecular dynamics}, J. Chem. Phys., 160 (2024), p.~034101.

\bibitem{gan2025rbe2d}
Z.~Gan, X.~Gao, J.~Liang, and Z.~Xu, {\em Random batch {E}wald method for dielectrically confined {C}oulomb systems}, SIAM J. Sci. Comput., 47 (2025), pp.~B846--B874.

\bibitem{gan2025fast}
Z.~Gan, X.~Gao, J.~Liang, and Z.~Xu, {\em Fast algorithm for {quasi-2D C}oulomb systems}, J. Comput. Phys., 524 (2025), p.~113733.

\bibitem{gao2026symmetry}
W.~Gao, Q.~Zhou, Q.~Zhang, and Z.~Xu, {\em Symmetry-preserving random batch {E}wald method for constant-potential simulation of electrochemical systems}, J. Comput. Phys., 555 (2026), p.~114789.

\bibitem{liang2023rbsog}
J.~Liang, Z.~Xu, and Q.~Zhou, {\em Random batch sum-of-{G}aussians method for molecular dynamics simulations of particle systems}, SIAM J. Sci. Comput., 45 (2023), pp.~B591--B617.

\bibitem{predescu2020useries}
C.~Predescu, A.~K. Lerer, R.~A. Lippert, B.~Towles, J.~P. Grossman, R.~M. Dirks, and D.~E. Shaw, {\em The $u$-series: {A} separable decomposition for electrostatics computation with improved accuracy}, J. Chem. Phys., 152 (2020), p.~084113.

\bibitem{liang2025useries}
J.~Liang, Z.~Xu, and Q.~Zhou, {\em Error estimate of the u-series method for molecular dynamics simulations}, Appl. Comput. Harmon. Anal., 77 (2025), p.~101759.

\bibitem{jiang2025dual}
S.~Jiang and L.~Greengard, {\em A dual-space multilevel kernel-splitting framework for discrete and continuous convolution}, Comm. Pure Appl. Math., 78 (2025), pp.~1086--1143.

\bibitem{liang2026esp}
J.~Liang, L.~Lu, A.~Barnett, L.~Greengard, and S.~Jiang, {\em Accelerating molecular dynamics simulations using fast {E}wald summation with prolates}, Nat. Commun., 17 (2026), p.~6681.

\bibitem{liang2026espnpt}
J.~Liang, L.~Lu, and S.~Jiang, {\em Fast {E}wald summation with prolates for charged systems in the {NPT} ensemble}, J. Comput. Phys., 566 (2026), p.~115286.

\bibitem{slepian1983comments}
D.~Slepian, {\em Some comments on {F}ourier analysis, uncertainty and modeling}, SIAM Rev., 25 (1983), pp.~379--393.

\bibitem{osipov2013prolate}
A.~Osipov, V.~Rokhlin, and H.~Xiao, {\em Prolate Spheroidal Wave Functions of Order Zero: Mathematical Tools for Bandlimited Approximation}, vol.~187 of Applied Mathematical Sciences, Springer, New York, 2013.

\bibitem{leimkuhler2015molecular}
B.~Leimkuhler and C.~Matthews, {\em Molecular Dynamics: With Deterministic and Stochastic Numerical Methods}, vol.~39 of Interdisciplinary Applied Mathematics, Springer, Cham, 2015.

\bibitem{kolafa1992cutoff}
J.~Kolafa and J.~W. Perram, {\em Cutoff errors in the {E}wald summation formulae for point charge systems}, Mol. Simul., 9 (1992), pp.~351--368.

\bibitem{stillinger1968general}
F.~H. Stillinger and R.~Lovett, {\em General restriction on the distribution of ions in electrolytes}, J. Chem. Phys., 49 (1968), pp.~1991--1994.

\bibitem{Hastings1970MonteCarlo}
W.~K. Hastings, {\em Monte {C}arlo sampling methods using {M}arkov chains and their applications}, Biometrika, 57 (1970), pp.~97--109.

\bibitem{liu1996metropolized}
J.~S. Liu, {\em Metropolized independent sampling with comparisons to rejection sampling and importance sampling}, Stat. Comput., 6 (1996), pp.~113--119.

\bibitem{wolff1999tabulated}
D.~Wolff and W.~G. Rudd, {\em Tabulated potentials in molecular dynamics simulations}, Comput. Phys. Commun., 120 (1999), pp.~20--32.

\bibitem{liang2022superscalability}
J.~Liang, P.~Tan, Y.~Zhao, L.~Li, S.~Jin, L.~Hong, and Z.~Xu, {\em Superscalability of the random batch {E}wald method}, J. Chem. Phys., 156 (2022), p.~014114.

\bibitem{mengersen1996rates}
K.~L. Mengersen and R.~L. Tweedie, {\em Rates of convergence of the {H}astings and {M}etropolis algorithms}, Ann. Statist., 24 (1996), pp.~101--121.

\bibitem{liang2026esperror}
J.~Liang, {\em Accurate error estimation and parameter selection for {E}wald summation with prolates}, J. Chem. Theory Comput.,  (2026).
\newblock \url{https://doi.org/10.1021/acs.jctc.6c01764}.

\bibitem{slepian1965some}
D.~Slepian, {\em Some asymptotic expansions for prolate spheroidal wave functions}, J. Math. and Phys., 44 (1965), pp.~99--140.

\bibitem{jin2020rbm}
S.~Jin, L.~Li, and J.-G. Liu, {\em Random batch methods ({RBM}) for interacting particle systems}, J. Comput. Phys., 400 (2020), p.~108877.

\bibitem{jin2022secondorder}
S.~Jin, L.~Li, and Y.~Sun, {\em On the random batch method for second order interacting particle systems}, Multiscale Model. Simul., 20 (2022), pp.~741--768.

\bibitem{leroy2024adaptive}
A.~Leroy, B.~Leimkuhler, J.~Latz, and D.~J. Higham, {\em Adaptive stepsize algorithms for {L}angevin dynamics}, SIAM J. Sci. Comput., 46 (2024), pp.~A3574--A3598.

\bibitem{nose1984unified}
S.~Nos{\'e}, {\em A unified formulation of the constant temperature molecular dynamics methods}, J. Chem. Phys., 81 (1984), pp.~511--519.

\bibitem{martyna1992nose}
G.~J. Martyna, M.~L. Klein, and M.~E. Tuckerman, {\em Nos{\'e}--{H}oover chains: {T}he canonical ensemble via continuous dynamics}, J. Chem. Phys., 97 (1992), pp.~2635--2643.

\bibitem{xu2024variance}
Z.~Xu, Y.~Zhao, and Q.~Zhou, {\em Variance-reduced random batch {L}angevin dynamics}, J. Chem. Phys., 161 (2024), p.~244110.

\bibitem{jones2011adaptive}
A.~Jones and B.~Leimkuhler, {\em Adaptive stochastic methods for sampling driven molecular systems}, J. Chem. Phys., 135 (2011), p.~084125.

\bibitem{jiang2026random}
Z.~Jiang, J.~Liang, and Q.~Zhou, {\em Random batch sum-of-{G}aussians method for molecular dynamics simulation of particle systems in the {NPT} ensemble}, arXiv preprint arXiv:2602.23582,  (2026).

\bibitem{berendsen1987spce}
H.~J.~C. Berendsen, J.~R. Grigera, and T.~P. Straatsma, {\em The missing term in effective pair potentials}, J. Phys. Chem., 91 (1987), pp.~6269--6271.

\bibitem{canongia2004litfsi}
J.~N. Canongia~Lopes and A.~A.~H. P{\'a}dua, {\em Molecular force field for ionic liquids composed of triflate or bistriflylimide anions}, J. Phys. Chem. B, 108 (2004), pp.~16893--16898.

\bibitem{liang2026prolate}
J.~Liang, L.~Lu, Y.~Ji, and S.~Jiang, {\em Prolate spheroidal wave functions enable fast and exponent-aware long-range machine learning interatomic potentials}, arXiv preprint arXiv:2606.06617,  (2026).

\bibitem{liang2020harmonic}
J.~Liang, J.~Yuan, E.~Luijten, and Z.~Xu, {\em Harmonic surface mapping algorithm for molecular dynamics simulations of particle systems with planar dielectric interfaces}, J. Chem. Phys., 152 (2020), p.~134109.

\bibitem{gao2026}
W.~Gao, T.~Zhao, Y.~Guo, J.~Liang, H.~Liu, M.~Luo, Z.~Luo, W.~Qin, Y.~Wang, Q.~Zhou, S.~Jin, and Z.~Xu, {\em {RBMD}: {A} molecular dynamics package enabling to simulate 10 million all-atom particles in a single graphics processing unit}, Commun. Comput. Phys., 39 (2026), pp.~296--322.

\bibitem{zhou2026rbmd}
Q.~Zhou, Y.~Guo, J.~Zhong, S.-H. Bo, T.~Zhao, and Z.~Xu, {\em {RBMD} 2.0: {R}andom batch molecular dynamics package for large-scale simulations on multi-{GPU} architectures}, arXiv preprint arXiv:2609.02694,  (2026).

\end{thebibliography}
\end{document}